\documentclass[aps,prd,twocolumn,superscriptaddress,nofootinbib,amsmath,amssymb,floatfix]{revtex4-2}
\usepackage[utf8]{inputenc}
\usepackage[T1]{fontenc}
\usepackage{lmodern,graphicx,xcolor,hyperref,tikz,mathtools,booktabs,microtype,array}
\hypersetup{hidelinks}

\allowdisplaybreaks[0]
\definecolor{lime}{HTML}{A6CE39}
\DeclareRobustCommand{\orcidicon}{\begin{tikzpicture}[baseline=-0.6ex]\draw[lime,fill=lime] (0,0) circle (0.16) node[white]{{\fontfamily{qag}\selectfont\tiny ID}};\draw[white,fill=white] (-0.0625,0.095) circle (0.007);\end{tikzpicture}\hspace{-1.5mm}}
\newcommand{\orcid}[1]{\href{https://orcid.org/#1}{\orcidicon}}

\newtheorem{theorem}{Theorem}
\newtheorem{proposition}[theorem]{Proposition}
\newtheorem{lemma}[theorem]{Lemma}
\newtheorem{corollary}[theorem]{Corollary}
\newcolumntype{L}[1]{>{\raggedright\arraybackslash}p{#1}}
\newcolumntype{C}[1]{>{\centering\arraybackslash}p{#1}}
\newcommand{\pf}{\emph{Proof.}\ }
\newcommand{\eop}{\hfill$\square$}
\newcommand{\ku}{\mathsf{u}}   
\newcommand{\kv}{\mathsf{v}}   
\newcommand{\Dil}{\mathcal{D}}   
\newcommand{\LL}{\mathcal{L}}    

\begin{document}

\title{Nonvacuum Schwarzschild solutions in localized Deser--Woodard gravity}

\author{Jos\'e Tarciso S. S. Junior\,\orcid{0009-0007-0450-2672}}
\email{tarcisiojunior17@gmail.com}
\affiliation{Faculdade de F\'isica, Programa de P\'os-Gradua\c{c}\~ao em F\'isica, Universidade Federal do Par\'a, 66075-110 Bel\'em, Par\'a, Brazil}
\author{Francisco S. N. Lobo\,\orcid{0000-0002-9388-8373}}
\email{fslobo@ciencias.ulisboa.pt}
\affiliation{Instituto de Astrof\'isica e Ci\^encias do Espa\c{c}o, Faculdade de Ci\^encias, Universidade de Lisboa, 1749-016 Lisbon, Portugal}
\affiliation{Departamento de F\'isica, Faculdade de Ci\^encias, Universidade de Lisboa, 1749-016 Lisbon, Portugal}
\author{Manuel E. Rodrigues\,\orcid{0000-0001-8586-0285}}
\email{esialg@gmail.com}
\affiliation{Faculdade de F\'isica, Programa de P\'os-Gradua\c{c}\~ao em F\'isica, Universidade Federal do Par\'a, 66075-110 Bel\'em, Par\'a, Brazil}
\affiliation{Faculdade de Ci\^encias Exatas e Tecnologia, Universidade Federal do Par\'a, Campus Universit\'ario de Abaetetuba, 68440-000 Abaetetuba, Par\'a, Brazil}
\author{Marcos V. de S. Silva\,\orcid{0000-0002-8080-9277}}
\email{marcos.vinicius@icen.ufpa.br}
\affiliation{Faculdade de F\'{\i}sica, Universidade Federal do Par\'{a}, Campus Universit\'{a}rio de Salin\'opolis, 68721-000, Salin\'opolis, Par\'{a}, Brazil}

\begin{abstract}
We show that exact Schwarzschild can carry a nonzero canonical massless-scalar stress tensor in the localized formulation of revised Deser--Woodard gravity. Auxiliary fields with nonzero homogeneous data supply an effective stress tensor that exactly cancels the physical scalar stress in the metric equation, while the coefficient of the Einstein tensor remains constant and can be chosen positive. The solution is smooth across both Kruskal horizons and the bifurcation sphere for smooth harmonic data and satisfies the null, weak, dominant, and strong energy conditions in the material sector. It exists throughout $r>0$ for globally affine distortions, including the zero distortion, and on screened domains with $Y<0$ for the revised Deser--Woodard distortion. In the static spherically symmetric sector, continuously differentiable auxiliary fields across the horizon force the total material stress tensor to vanish, provided it is continuous there. We also construct variational realizations of conserved Hessian sources, which violate the null energy condition on or just inside the future horizon, and characterize analytic harmonic modes across both horizons. Under the causal inverse-d'Alembertian prescription with vanishing auxiliary Cauchy data on a globally hyperbolic Ricci-flat domain, uniqueness of the auxiliary wave equations forces the material stress tensor to vanish. The nonzero sources thus require homogeneous auxiliary data; their existence for $f\equiv0$, where the nonlocal theory reduces to general relativity, reflects the enlargement of the solution space by localization. The perturbative stability of the canonical-scalar branch remains open.
\end{abstract}
\maketitle

\section{Introduction}

The Schwarzschild geometry~\cite{Schwarzschild1916} is Ricci flat, but the interpretation of its material content depends on the gravitational field equations. In general relativity, $G_{\mu\nu}=0$ implies that the total stress tensor vanishes. In modified gravity, the field equations contain additional geometric or auxiliary contributions, and a Ricci-flat metric need not, by itself, exclude a nonzero matter source. Whether such a configuration is an actual solution requires more than matching a formal effective stress tensor: the matter must arise from a specified action, satisfy its Euler--Lagrange equations, and obey the required regularity and boundary conditions.

Nonlocal gravity makes this distinction particularly important. The revised Deser--Woodard (DW) model contains inverse wave operators, represented in its localized formulation by scalar fields $X,Y$ and multipliers $U,V$, together with a distortion function $f(Y)$ \cite{DeserWoodard2007,DeserWoodard2019,Woodard2018,Park2018}. The local differential equations admit homogeneous auxiliary solutions. Equivalence with the causal nonlocal equations requires choosing the auxiliary data specified by the inverse operators. The distinction between homogeneous modes of the unrestricted local system and excitations of the retarded nonlocal model is discussed in Refs.~\cite{DeserWoodard2013,FoffaMaggioreMitsou2014}. In addition to general and affine distortion functions, we explicitly examine that of Ref.~\cite{DeserWoodard2019}, which vanishes for $Y\le0$. The matched small-$Y$ behavior in Eq.~(45) of that reference gives $f(0)=f_Y(0)=0$.

The central question of this paper is therefore precise: can an \emph{exact} Schwarzschild geometry support a nonzero physical $T_{\mu\nu}$, and, if so, under which assumptions on the auxiliary fields, matter action, horizon regularity, and nonlocal prescription? We distinguish three levels: (i) solving the auxiliary equations; (ii) satisfying the complete localized metric and matter equations; and (iii) imposing the original causal prescription. We also distinguish nonconstant auxiliary fields with $T_{\mu\nu}=0$ (stealth configurations) from genuine material sources. Chen and Park derived the static vacuum auxiliary equations on exact Schwarzschild and studied their implications for perturbations of that background~\cite{NonlocalQNM2021}. D'Agostino and De Falco constructed deformations of Schwarzschild in the revised model and studied their quasinormal modes and gravitational perturbations~\cite{DagostinoBackground2025,Dagostino2025,Dagostino2026}. Here the Schwarzschild metric is held fixed and the physical stress tensor is determined as part of the solution.

Our principal example uses a canonical massless scalar and auxiliary fields built from the same harmonic function. The scalar satisfies its Euler--Lagrange equation, and the auxiliary kinetic tensor balances its stress while $W=1+U+f(Y)$ is constant. Taking smooth harmonic data on a Kruskal Cauchy surface gives a solution regular across both horizons. This construction works throughout $r>0$ for globally affine $f$, including $f\equiv0$, and on domains with $Y<0$ for the screened distortion of Ref.~\cite{DeserWoodard2019}. The $f\equiv0$ case, for which the original nonlocal theory reduces to general relativity, makes explicit the role of the enlarged auxiliary solution space and should not be read as a nonvacuum Schwarzschild solution of general relativity. Under the strict retarded prescription with zero auxiliary data on a globally hyperbolic Ricci-flat domain, uniqueness of the auxiliary wave equations gives $T_{\mu\nu}=0$.

In the stationary, spherically symmetric sector, auxiliary fields that are continuously differentiable across the horizon are constant, and the total stress tensor then vanishes if it is continuous there. The same static analysis yields a matter constraint at the photon sphere and a scalar--magnetic realization whose couplings diverge at $r=2M$. Time-dependent harmonics yield conserved Hessian sources that can be smooth through the horizon. We give an explicit two-scalar sigma-model realization and examine its kinetic signature and null energy condition: at the future horizon its kinetic matrix is not positive definite, and the null energy condition fails there or immediately inside. Kruskal coordinates \cite{Chandrasekhar1983} also give analytic boost-weight modes through both horizons and the bifurcation sphere. Their local series and radial asymptotics specify explicit harmonic inputs for the exact localized solutions. The full localized perturbation problem and the causal evolution of auxiliary data through collapse remain open.

The paper is organized as follows. Section~\ref{sec:model} presents the localized equations, their Bianchi identity, three exact constructions on Ricci-flat backgrounds (stealth, Hessian, and canonical-scalar sources), and the consequences of the strict retarded prescription. Section~\ref{sec:static} treats static solutions; Sec.~\ref{sec:EF} proves horizon-regularity results; and Sec.~\ref{sec:matter} develops the scalar--magnetic reconstruction. Section~\ref{sec:dyn} gives the time-dependent Eddington--Finkelstein (EF) solutions and their matter realization. Section~\ref{sec:kruskal} develops the Kruskal formulation, explicit harmonic solutions, analytic modes across both horizons, their numerical checks and radial asymptotics in Sec.~\ref{sec:modechecks}, and a canonical-scalar source regular across both horizons for $r>0$ and satisfying all standard material energy conditions. Section~\ref{sec:admiss} assesses physical admissibility, including energy conditions, kinetic signature, and the sign of $W$; finally, Sec.~\ref{sec:disc} summarizes the results and outstanding limitations.

We adopt signature $(+,-,-,-)$ and $\kappa^2=8\pi G$, where $G$ is Newton's gravitational constant, and use units with the speed of light equal to one. The metric is $g_{\mu\nu}$, $g=\det(g_{\mu\nu})$, $\Gamma^\rho_{\mu\nu}$ its Levi-Civita connection, $\nabla$ its covariant derivative, and $\Box=g^{\mu\nu}\nabla_\mu\nabla_\nu$. Our curvature convention is $R^\rho{}_{\sigma\mu\nu}=\partial_\mu\Gamma^\rho_{\nu\sigma}-\partial_\nu\Gamma^\rho_{\mu\sigma}+\Gamma^\rho_{\mu\lambda}\Gamma^\lambda_{\nu\sigma}-\Gamma^\rho_{\nu\lambda}\Gamma^\lambda_{\mu\sigma}$, with $R_{\mu\nu}=R^\rho{}_{\mu\rho\nu}$, $R=g^{\mu\nu}R_{\mu\nu}$, and $G_{\mu\nu}=R_{\mu\nu}-g_{\mu\nu}R/2$. Parentheses on indices denote normalized symmetrization. Schwarzschild coordinates are $(t,r,\theta,\phi)$, ingoing EF coordinates are $(v,r,\theta,\phi)$, and Kruskal null coordinates are $\ku=T-Z$, $\kv=T+Z$, with $T,Z$ the Kruskal time and spatial coordinates. We set $M>0$ to be the geometrized Schwarzschild mass, $r$ the areal radius, $A(r)=1-2M/r$, $\rho=r/(2M)$, and $d\Omega^2=d\theta^2+\sin^2\theta\,d\phi^2$. We use $\rho_{\rm m}$ for material energy density, $H$ for a harmonic function ($\Box H=0$), $\varphi$ for a physical scalar field (the scalar of the static matter model in Sec.~\ref{sec:matter} and a canonical massless scalar in Corollary~\ref{cor:screened}(b) and Sec.~\ref{sec:kruskal}), and $\Phi^A$ for the two sigma-model fields. NEC, WEC, DEC, and SEC denote the null, weak, dominant, and strong energy conditions, respectively. Primes denote derivatives with respect to the radial variable specified locally, and $f_Y=df/dY$.

\section{Localized model: conventions and exact identities}
\label{sec:model}
\subsection{Action and field equations}
With the conventions specified in the Introduction, the Einstein--Hilbert term carries a \emph{negative} prefactor, and the localized action is
\begin{equation}\label{eq:action}
\begin{aligned}
S={}&-\frac{1}{2\kappa^2}\int d^4x\sqrt{-g}\,\bigl[WR+\nabla_\mu U\nabla^\mu X\\
&\qquad+V(\nabla X)^2+\nabla_\mu V\nabla^\mu Y\bigr]+S_{\rm m}[g,\Psi].
\end{aligned}
\end{equation}
Here $S_{\rm m}[g,\Psi]$ is the matter action, $\Psi$ collectively denotes the matter fields, $W\equiv1+U+f(Y)$ is dimensionless, and $T_{\mu\nu}\equiv 2(\sqrt{-g})^{-1}\delta S_{\rm m}/\delta g^{\mu\nu}$ is the physical matter stress tensor. Varying $U,V,X,Y$ gives
\begin{align}
\Box X&=R,&\Box Y&=(\nabla X)^2,\label{eq:aux1}\\
\Box V&=Rf_Y,&\Box U&=-2\nabla_\mu(V\nabla^\mu X).\label{eq:aux2}
\end{align}
Varying the metric gives $\mathcal E_{\mu\nu}=\kappa^2T_{\mu\nu}$ with
\begin{equation}
\mathcal E_{\mu\nu}\equiv WG_{\mu\nu}+(g_{\mu\nu}\Box-\nabla_\mu\nabla_\nu)W+K_{\mu\nu}-\tfrac12g_{\mu\nu}K,
\label{eq:grav}
\end{equation}
\begin{equation}
K_{\mu\nu}=\nabla_{(\mu}U\nabla_{\nu)}X+V\nabla_\mu X\nabla_\nu X+\nabla_{(\mu}V\nabla_{\nu)}Y,
\end{equation}
and $K=g^{\mu\nu}K_{\mu\nu}$. The tensor $K_{\mu\nu}$ is a gravitational (auxiliary) contribution, not ordinary matter. The overall sign in Eq.~\eqref{eq:action} is the one for which $T_{\mu\nu}$, defined as above, enters Eq.~\eqref{eq:grav} with the sign shown. In the signature $(-+++)$ used in Ref.~\cite{DeserWoodard2019} the same model reads $S=\frac{1}{2\kappa^2}\int d^4x\sqrt{-g}\,[WR+\nabla_\mu U\nabla^\mu X+V(\nabla X)^2+\nabla_\mu V\nabla^\mu Y]+S_{\rm m}$, with $T_{\mu\nu}=-2(\sqrt{-g})^{-1}\delta S_{\rm m}/\delta g^{\mu\nu}$, and Eqs.~\eqref{eq:aux1}--\eqref{eq:grav} keep exactly the same form. Under $g_{\mu\nu}\to-g_{\mu\nu}$, the connection, $R_{\mu\nu}$ and $G_{\mu\nu}$ are invariant, while $R$, $\Box$ and scalar gradient contractions change sign. Thus the auxiliary equations and $X=\Box^{-1}R$ retain their form. In the metric equation, the two sign changes in $g_{\mu\nu}\Box W$ and $g_{\mu\nu}K$ cancel, and the covariant Hessian and $K_{\mu\nu}$ are unchanged.

On the constraint surface~\eqref{eq:aux1}, Eq.~\eqref{eq:action} reduces, up to boundary terms, to $S=-\frac{1}{2\kappa^2}\int d^4x\sqrt{-g}\,R\,[1+f(Y)]+S_{\rm m}$. Since Eq.~\eqref{eq:aux1} fixes $X$ and $Y$ only up to homogeneous solutions, this is the revised DW action, with $Y=\Box^{-1}(\nabla\Box^{-1}R)^2$ \cite{DeserWoodard2019}, only once the inverse d'Alembertians and their homogeneous data have been fixed; this choice is discussed in Sec.~\ref{sec:prescription}.\par

\subsection{A generalized Bianchi identity}
\begin{proposition}\label{prop:bianchi}
Identically (for arbitrary sufficiently smooth $g,U,V,X,Y$ and $f$)
\begin{equation}
\begin{aligned}
\nabla^\mu\mathcal E_{\mu\nu}=-\tfrac12\bigl[&(R-\Box X)\nabla_\nu U+((\nabla X)^2-\Box Y)\nabla_\nu V\\
&-(\Box U+2\nabla_\mu(V\nabla^\mu X))\nabla_\nu X\\
&+(f_YR-\Box V)\nabla_\nu Y\bigr].
\end{aligned}
\end{equation}
Hence, whenever Eqs.~\eqref{eq:aux1}--\eqref{eq:aux2} hold, $\nabla^\mu\mathcal E_{\mu\nu}=0$ and the source in Eq.~\eqref{eq:grav} is necessarily conserved, $\nabla^\mu T_{\mu\nu}=0$.
\end{proposition}
\pf The gravitational action is diffeomorphism invariant. Under the active diffeomorphism generated by a compactly supported $\xi$, $\delta g^{\mu\nu}=\mathcal L_\xi g^{\mu\nu}=-2\nabla^{(\mu}\xi^{\nu)}$ and $\delta\Phi=\mathcal L_\xi\Phi=\xi^\nu\nabla_\nu\Phi$ for $\Phi\in\{U,V,X,Y\}$ (same $\xi$, so the relative sign is fixed), the variation vanishes for arbitrary $\xi$; integrating by parts gives $2\nabla^\mu\mathcal E_{\mu\nu}=-\sum_\Phi E_\Phi\nabla_\nu\Phi$, where $E_U=R-\Box X$, $E_V=(\nabla X)^2-\Box Y$, $E_X=-\Box U-2\nabla_\mu(V\nabla^\mu X)$, $E_Y=f_YR-\Box V$ are the Euler--Lagrange expressions. As a check, the $W$-dependent part gives $\nabla^\mu[WG_{\mu\nu}+(g_{\mu\nu}\Box-\nabla_\mu\nabla_\nu)W]=-\tfrac12R\nabla_\nu W$. \eop

We verified the identity independently for the static metric $ds^2=A\,dt^2-A^{-1}dr^2-r^2d\Omega^2$ with arbitrary $A(r)$, without imposing $R=0$ or the auxiliary equations. Subtracting the right-hand side of Proposition~\ref{prop:bianchi} from the component divergence gives zero identically for $\nu=t,r$. This calculation checks the overall factor $-\tfrac12$ and the relative signs of the Hessian and kinetic terms. For an independent numerical check, we used a Lorentzian metric with dependence on all four coordinates, arbitrary auxiliary fields and a nonaffine $f$. Multivariate Taylor-series differentiation in double precision gives a residual of $3\times10^{-15}$ for a right-hand side of magnitude $3.7$. Reversing the sign of the $(g\Box-\nabla\nabla)W$ term or the $K$ terms gives residuals of $1.2$ and $7.4$, respectively.

\subsection{Exact constructions on Ricci-flat backgrounds}
Let $(\mathcal M,g)$ be Ricci flat ($R_{\mu\nu}=0$) and let $H$ be a smooth \emph{harmonic} function, $\Box H=0$.

\begin{lemma}[stealth family]\label{lem:stealth}
Let $x\ne0$, $b,U_0,Y_0,f_0$ be constants and set
\begin{equation}
\begin{gathered}
X=xH,\quad V=bH,\quad Y=Y_0+\tfrac12x^2H^2,\\
U=U_0-bxH^2,\quad f(Y)=f_0+\tfrac{2b}{x}(Y-Y_0).
\end{gathered}\label{eq:stealth}
\end{equation}
Then Eqs.~\eqref{eq:aux1}--\eqref{eq:aux2} hold, $K_{\mu\nu}=0$, $W=1+U_0+f_0$ is constant, and Eq.~\eqref{eq:grav} holds with $T_{\mu\nu}=0$.
\end{lemma}
\pf Ricci flatness gives $R=0$. Since $\Box H=0$, $\Box X=x\Box H=0$ and $\Box V=b\Box H=0$. Using the product rule,
\begin{equation}
\Box(H^2)=2H\Box H+2(\nabla H)^2=2(\nabla H)^2,
\end{equation}
we obtain $\Box Y=x^2(\nabla H)^2=(\nabla X)^2$. The remaining auxiliary equation holds because
\begin{equation}
\begin{aligned}
\Box U&=-2bx(\nabla H)^2,\\
-2\nabla_\mu(V\nabla^\mu X)&=-2bx\nabla_\mu(H\nabla^\mu H)\\
&=-2bx(\nabla H)^2.
\end{aligned}
\end{equation}
For the kinetic tensor, the three contributions are proportional to $H\nabla_\mu H\nabla_\nu H$, with coefficients $-2bx^2$, $bx^2$, and $bx^2$; therefore $K_{\mu\nu}=0$. Finally,
\begin{equation}
W=1+U_0-bxH^2+f_0+\frac{2b}{x}\,\frac{x^2H^2}{2}=1+U_0+f_0.
\end{equation}
Thus $\nabla_\mu W=0$ and, on the Ricci-flat background, every term of $\mathcal E_{\mu\nu}$ vanishes. Equation~\eqref{eq:grav} then gives $T_{\mu\nu}=0$. \eop

\noindent The distortion function belongs to the definition of the theory, not to the solution: Lemma~\ref{lem:stealth} applies to models whose $f$ is affine on the range of $Y$ attained in the domain. For a prescribed affine function $f(Y)=\alpha Y+\beta$ on this range, the constants must satisfy $b=x\alpha/2$ and $f_0=\beta+\alpha Y_0$. The same restriction applies to the stealth families derived from this lemma in Secs.~\ref{sec:static}, \ref{sec:dyn} and \ref{sec:kruskal} and to Theorem~\ref{thm:canonical} (which in addition requires a positive slope). For the revised model, whose $f$ vanishes for $Y\le0$ \cite{DeserWoodard2019}, the corresponding statements are given in Corollary~\ref{cor:screened}. For any $f$ differentiable at $Y_0$, the configuration $X=0$, $Y=Y_0$, $U=U_0$, $V=bH$ is also a stealth solution, and Lemma~\ref{lem:hess} and Proposition~\ref{prop:retarded} below only require $f$ to be finite and differentiable at $Y=0$, as is the case for the revised model, with $f(0)=f_Y(0)=0$ \cite{DeserWoodard2019}.\par

\begin{corollary}[screened sector]\label{cor:screened}
Let $f$ vanish for $Y\le0$, as in the revised DW model \cite{DeserWoodard2019}, and let $\mathcal O$ be a Ricci-flat domain on which $H$ is bounded. The following configurations, which have $Y<0$ on $\mathcal O$ and $W=1+U_0$, solve the localized system~\eqref{eq:aux1}--\eqref{eq:grav}.

(a) Any harmonic $X$, any $Y<0$ with $\Box Y=(\nabla X)^2$, $V=0$ and $U=U_0$, for instance $X=xH$ and $Y=Y_0+\tfrac12x^2H^2$ with $Y_0<-\tfrac12x^2\sup_{\mathcal O}H^2$. Then $K_{\mu\nu}=0$ and $T_{\mu\nu}=0$.

(b) $X=0$, $Y=Y_0+aH$, $V=bH$ and $U=U_0$, with constants $ab>0$ and $Y_0<-\sup_{\mathcal O}(aH)$. Then $K_{\mu\nu}=ab\nabla_\mu H\nabla_\nu H$ and
\begin{equation}\label{eq:screenedT}
\kappa^2T_{\mu\nu}=ab\bigl[\nabla_\mu H\nabla_\nu H-\tfrac12g_{\mu\nu}(\nabla H)^2\bigr],
\end{equation}
which is the stress tensor of the canonical massless scalar $\varphi=\sqrt{ab}\,H/\kappa$, with $S_{\rm m}=\frac12\int d^4x\sqrt{-g}\,\nabla_\mu\varphi\nabla^\mu\varphi$. Its field equation $\Box\varphi=0$ holds, and the source obeys NEC, WEC, DEC and SEC (Sec.~\ref{sec:kcanonical}). The matter tensor is nonzero precisely where $\nabla_\mu H\neq0$ and is therefore not identically zero whenever $H$ is nonconstant on a connected domain.

For $H_+$ of Eq.~\eqref{eq:Hplus}, $\mathcal O$ can be chosen as a relatively compact neighborhood of a compact segment of the future horizon $\ku=0$, $\kv>0$, whose closure lies in $\mathcal D_+=\{\kv>0,\ \ku\kv<1\}$, where $H_+$ is smooth; $H_+$ is then bounded on $\mathcal O$. Both configurations admit a positive coefficient of the Einstein tensor by choosing $U_0>-1$, so that $W>0$. These configurations solve the localized system only: the causal zero-data prescription excludes them (Proposition~\ref{prop:retarded}).
\end{corollary}
\pf Since $Y<0$, $f$ and $f_Y$ vanish on the range of $Y$, so $W=1+U_0$ and, with $R=0$, Eqs.~\eqref{eq:aux1}--\eqref{eq:aux2} reduce to $\Box X=0$, $\Box Y=(\nabla X)^2$, $\Box V=0$ and $\Box U=-2\nabla_\mu(V\nabla^\mu X)$. In (a) these hold by hypothesis and because $V=0$ and $U$ is constant, which also give $K_{\mu\nu}=0$; hence $\mathcal E_{\mu\nu}=0$ and $T_{\mu\nu}=0$ (for $X=xH$ with $x\neq0$, this corresponds to Lemma~\ref{lem:stealth} with $b=f_0=0$). In (b), $X=0$ and $\Box H=0$ give all four equations, and the only nonzero term of $K_{\mu\nu}$ is $\nabla_{(\mu}V\nabla_{\nu)}Y=ab\nabla_\mu H\nabla_\nu H$; with $G_{\mu\nu}=0$ and constant $W$, Eq.~\eqref{eq:grav} becomes $\kappa^2T_{\mu\nu}=K_{\mu\nu}-\tfrac12g_{\mu\nu}K$, i.e., Eq.~\eqref{eq:screenedT}. Varying $S_{\rm m}$ gives $T_{\mu\nu}=\nabla_\mu\varphi\nabla_\nu\varphi-\tfrac12g_{\mu\nu}(\nabla\varphi)^2$, which coincides with Eq.~\eqref{eq:screenedT}. If $T_{\mu\nu}$ vanishes at a point, so does its trace $-ab(\nabla H)^2/\kappa^2$, and Eq.~\eqref{eq:screenedT} then gives $\nabla_\mu H\nabla_\nu H=0$, i.e., $\nabla_\mu H=0$. \eop
\par

\noindent Both parts of Corollary~\ref{cor:screened} also hold for $f\equiv0$, for which the nonlocal action reduces to the Einstein--Hilbert action. In this case, neither the negativity of $Y$ nor the boundedness of $H$ is required. Consequently, any globally smooth harmonic function on the Kruskal manifold can be employed in part~(b), yielding a configuration that is regular across both horizons and the bifurcation sphere, with a physical matter source satisfying all standard energy conditions.

Furthermore, part~(b) extends to any distortion function that is affine on the range of $Y$, say $f(Y)=\alpha Y+\beta$. Taking $U=U_0-a\alpha H$ gives the constant $W=1+U_0+\alpha Y_0+\beta$ and leaves the stress tensor in Eq.~\eqref{eq:screenedT} unchanged. If $f$ is globally affine, the boundedness restriction on $H$ can again be removed.

These configurations are therefore supported by the homogeneous modes of the localized system and do not rely on a nonzero distortion function. In part~(b), the pair $(V,Y)$ carries the effective stress tensor $-(K_{\mu\nu}-\tfrac12g_{\mu\nu}K)/\kappa^2=-T_{\mu\nu}$, which exactly balances the canonical scalar contribution (cf.\ Sec.~\ref{sec:kcanonical}). A similar interpretation applies to Lemma~\ref{lem:hess} below, where the compensation instead originates from the Hessian of the homogeneous auxiliary field $U$.

Although the physical matter in part~(b) satisfies all standard energy conditions, this does not establish the dynamical stability of the complete localized system. In particular, the compensating auxiliary contribution has the opposite sign to that of the physical scalar. The causal prescription removes these homogeneous modes, as demonstrated in Proposition~\ref{prop:retarded}.\par

\begin{lemma}[Hessian source]\label{lem:hess}
Take $X=Y=V=0$, $f(0)=f_0$ with finite $f_Y(0)$, and $U=U_0+U_1H$. Then Eqs.~\eqref{eq:aux1}--\eqref{eq:aux2} hold, $K_{\mu\nu}=0$, $W=w_0+U_1H$ with $w_0\equiv1+U_0+f_0$, and
\begin{equation}
\kappa^2T_{\mu\nu}=-U_1\,\nabla_\mu\nabla_\nu H .\label{eq:hessT}
\end{equation}
This tensor is symmetric, traceless and covariantly conserved: $\nabla^\mu\nabla_\mu\nabla_\nu H=\nabla_\nu\Box H+R_{\nu\rho}\nabla^\rho H=0$.
\end{lemma}
\pf Since $R_{\mu\nu}=0$, we have $R=0$. The choices $X=Y=V=0$ satisfy the first three auxiliary equations, while the fourth reduces to $\Box U=U_1\Box H=0$. All terms in $K_{\mu\nu}$ vanish. Furthermore,
\begin{equation}
W=1+U_0+f_0+U_1H=w_0+U_1H,\qquad \Box W=0.
\end{equation}
Since $G_{\mu\nu}=0$, the metric equation~\eqref{eq:grav} becomes
\begin{equation}
\kappa^2T_{\mu\nu}=-\nabla_\mu\nabla_\nu W=-U_1\nabla_\mu\nabla_\nu H.
\end{equation}
The Hessian is symmetric because covariant derivatives commute on a scalar. Its trace is
\begin{equation}
\kappa^2 T^\mu{}_{\mu}=-U_1\Box H=0.
\end{equation}
Finally, commuting the covariant derivatives of the one-form $\nabla_\nu H$ gives
\begin{equation}
\begin{aligned}
\kappa^2\nabla^\mu T_{\mu\nu}&=-U_1\nabla^\mu\nabla_\mu\nabla_\nu H\\
&=-U_1\bigl(\nabla_\nu\Box H+R_{\nu\rho}\nabla^\rho H\bigr)=0.
\end{aligned}
\end{equation}
The source is nonzero precisely where $U_1\nabla_\mu\nabla_\nu H\neq0$. This lemma constructs a source compatible with the localized metric equations; its realization by a matter action is a separate requirement. \eop

\noindent Lemma~\ref{lem:stealth} shows that nonconstant auxiliary fields, even regular ones, do not imply $T_{\mu\nu}\neq0$. Lemma~\ref{lem:hess} shows that a nonzero conserved source is compatible with the localized equations on exact Schwarzschild; whether it can be generated by a matter \emph{action} is a separate question (Secs.~\ref{sec:matter}, \ref{sec:dyn}, \ref{sec:kruskal}). In the screened sector of the revised model, Corollary~\ref{cor:screened}(b) already gives a nonzero source generated by a canonical scalar action.

\subsection{Localized system versus causal nonlocal model}
\label{sec:prescription}
In the causal DW model every inverse d'Alembertian in the field equations is retarded: although a formal variation of the nonlocal action generates adjoint (advanced) operators, the causal prescription solves all four auxiliary equations, including those for the multipliers $U$ and $V$, with retarded boundary conditions \cite{DeserWoodard2019}. Let $\mathcal O$ be a globally hyperbolic domain with Cauchy hypersurface $\Sigma_0$ and $R_{\mu\nu}=0$ on $\mathcal O$, and let $\Box^{-1}_{\rm ret}$ be the retarded inverse built from $\Sigma_0$ with \emph{vanishing} Cauchy data, $\Phi|_{\Sigma_0}=n^\mu\nabla_\mu\Phi|_{\Sigma_0}=0$ for $\Phi\in\{X,Y,U,V\}$.\par
\begin{proposition}\label{prop:retarded}
On $\mathcal O$, the causal model gives $X=Y=V=U=0$, hence $W=1+f(0)$ ($W=1$ for the distortion function of Ref.~\cite{DeserWoodard2019}, which vanishes for $Y\le0$), $K_{\mu\nu}=0$, $T_{\mu\nu}=0$.
\end{proposition}
\pf On the stated globally hyperbolic domain, $R=0$ makes the equation for $X$ homogeneous. The prescribed vanishing Cauchy data and uniqueness for the scalar wave equation imply $X=0$. Consequently $(\nabla X)^2=0$, so the equation for $Y$ is homogeneous and the same uniqueness argument gives $Y=0$. Since $Rf_Y=0$ for finite $f_Y(0)$, $V$ also solves a homogeneous wave equation with zero data and hence $V=0$. The source in the $U$ equation now vanishes, implying $U=0$. Therefore $W=1+f(0)$ is constant, $K_{\mu\nu}=0$, and $\mathcal E_{\mu\nu}=0$. The metric equation gives $T_{\mu\nu}=0$. This conclusion relies on the zero-data prescription, not merely on Ricci flatness. \eop

\noindent Every nonconstant solution constructed in this paper is therefore a solution of the \emph{localized} system, or of a ``data-extended'' prescription $\Box^{-1}_{\Sigma_0;\,{\rm data}}S=\int G_{\rm ret}S+h$, where $h$ is the homogeneous solution with prescribed Cauchy data on $\Sigma_0$. The strict DW prescription is the zero-data case. Nonzero data may be thought of as encoding the past history of $R$ (e.g.\ of a collapsing source); we do not pursue this here.

\section{Static spherical sector in Schwarzschild coordinates}
\label{sec:static}
\subsection{Geometry}
For $ds^2=A\,dt^2-A^{-1}dr^2-r^2d\Omega^2$, $A=1-2M/r$, and radial $F(r)$,
\begin{equation}
\Box F=-\frac1{r^2}(r^2AF')',\qquad(\nabla F)^2=-A(F')^2.\label{eq:box}
\end{equation}
These are radial identities on both $r>2M$ and $0<r<2M$ (where $r$ is timelike). A real orthonormal coframe is $(\sqrt A\,dt,dr/\sqrt A,r\,d\theta,r\sin\theta\,d\phi)$ for $A>0$ and $(dr/\sqrt{-A},\sqrt{-A}\,dt,r\,d\theta,r\sin\theta\,d\phi)$ for $A<0$. The horizon is an exchange of the causal roles of $t$ and $r$, not a change of signature, and no static diagonal tetrad is regular at $A=0$.

\subsection{Reduction of the metric equations and master constraint}
Section III of Ref.~\cite{NonlocalQNM2021} derives the static vacuum condition $W'=0$ and the auxiliary radial first integrals on Schwarzschild. We retain the physical source in the component equations to obtain the corresponding matter constraint. The integration below writes the auxiliary profiles explicitly and keeps track of their homogeneous constants.

For radial $W(r)$ the mixed Hessian components are $\nabla^t{}_t W=-\tfrac12A'W'$, $\nabla^r{}_rW=-AW''-\tfrac12A'W'$, $\nabla^\theta{}_\theta W=-AW'/r$. Define $D^\mu{}_\nu\equiv\delta^\mu{}_\nu\Box W-\nabla^\mu\nabla_\nu W$:
\begin{align}
D^t{}_t&=-AW''-\tfrac12A'W'-\tfrac{2A}{r}W',\nonumber\\
D^r{}_r&=-\tfrac12A'W'-\tfrac{2A}{r}W',\label{eq:Dgen}\\
D^\theta{}_\theta&=-AW''-A'W'-\tfrac{A}{r}W'.\nonumber
\end{align}
For static radial auxiliary fields the only nonzero component of $K_{\mu\nu}$ is
\begin{equation}
K_{rr}=X'(U'+VX')+V'Y',\label{eq:Q}
\end{equation}
so $K=-AK_{rr}$ and $K^\mu{}_\nu-\tfrac12\delta^\mu{}_\nu K=\tfrac12A\,{\rm diag}(1,-1,1,1)K_{rr}$. The independent equations are
\begin{equation}
\begin{aligned}
\kappa^2T^t{}_t&=D^t{}_t+\tfrac12AK_{rr},\\
\kappa^2T^r{}_r&=D^r{}_r-\tfrac12AK_{rr},\\
\kappa^2T^\theta{}_\theta&=D^\theta{}_\theta+\tfrac12AK_{rr}.
\end{aligned}\label{eq:static}
\end{equation}
In vacuum, multiplying by nonvanishing radial factors ($2r^2,-2r^2,-2r$) gives
\begin{align}
0&=(6M-4r)W'+r(r-2M)(K_{rr}-2W''),\label{eq:e1}\\
0&=(-6M+4r)W'+r(r-2M)K_{rr},\label{eq:e2}\\
0&=2W'+(2M-r)(K_{rr}-2W'').\label{eq:e3}
\end{align}
\begin{proposition}[master constraint]\label{prop:master}
For static radial fields, $K$ drops out of the difference of the $tt$ and $\theta\theta$ equations:
\begin{equation}
\frac{(3M-r)}{r^2}\,W'=\kappa^2\bigl(T^t{}_t-T^\theta{}_\theta\bigr).\label{eq:master0}
\end{equation}
In vacuum, $W'=0$ on any connected interval (also across $r=3M$, by continuity), hence $W=w_0$ and $K_{rr}=0$.
\end{proposition}
\pf The auxiliary kinetic contribution to the $tt$ and angular mixed equations is the same, $AK_{rr}/2$, and therefore cancels in their difference. Using Eq.~\eqref{eq:Dgen},
\begin{equation}
\begin{aligned}
\kappa^2(T^t{}_t-T^\theta{}_\theta)&=D^t{}_t-D^\theta{}_\theta\\
&=\Bigl(\frac{A'}2-\frac Ar\Bigr)W'=\frac{3M-r}{r^2}W'.
\end{aligned}
\end{equation}
In vacuum, $W'=0$ wherever $r\neq3M$. Continuity of $W'$ extends this result through $r=3M$; hence $W$ is constant throughout the connected interval. Substituting $W'=W''=0$ into the radial equation in Eq.~\eqref{eq:static} gives $AK_{rr}=0$. Away from the horizon $A\neq0$, so $K_{rr}=0$, with the result extended through a regular horizon by continuity when applicable. The argument uses vacuum; for nonzero matter the right-hand side of the master constraint remains. \eop

\noindent The conclusion $W'=0$ follows from the \emph{vacuum} static equations but is not generally required when $T_{\mu\nu}\neq0$. Equation~\eqref{eq:master0} relates $W'$ to $T^t{}_t-T^\theta{}_\theta$, which in the exterior, with $T^\mu{}_\nu={\rm diag}(\rho_{\rm m},-p_r,-p_t,-p_t)$, equals $\rho_{\rm m}+p_t$ rather than the pressure anisotropy $p_t-p_r$. For $W'$ finite at $r=3M$, Eq.~\eqref{eq:master0} gives $\rho_{\rm m}+p_t=0$ there: the null energy condition along tangential null directions is saturated on the photon sphere.

\subsection{General static solution of the auxiliary system}
Let
\begin{equation}
\chi(r)=\frac1{2M}\ln\Bigl|1-\frac{2M}{r}\Bigr|,\qquad\chi'=\frac1{r^2A}.\label{eq:chi}
\end{equation}
The absolute value gives separate real branches on $r>2M$ and $0<r<2M$. In the interior the logarithm is $\ln(2M/r-1)$.

\begin{proposition}[static auxiliary fields]\label{prop:staticaux}
Radial solutions of Eqs.~\eqref{eq:aux1}--\eqref{eq:aux2} on $R=0$ are
\begin{align}
X&=X_c+x\chi,&V&=V_c+b\chi,\label{eq:XV}\\
Y&=Y_c+c_Y\chi+\tfrac12x^2\chi^2,\label{eq:Y}\\
U&=U_c+(c_U-2xV_c)\chi-bx\chi^2,\label{eq:U}
\end{align}
and
\begin{equation}
K_{rr}=(xc_U+bc_Y-x^2V_c)\,\chi'^2.\label{eq:Qval}
\end{equation}
For $x\neq0$ and \emph{affine} $f$, the conditions $W'=0$, $K_{rr}=0$ hold iff $c_U=0$, $bc_Y=x^2V_c$ and $f_Y=2b/x$. These are exactly the stealth configurations of Lemma~\ref{lem:stealth} with $H=\chi+h_0$, $h_0=c_Y/x^2$, up to the constant shift $X_c-xh_0$ of $X$, which drops out of all the equations; the simplest member, $X_c=Y_c=c_Y=V_c=U_c=c_U=0$, is the case $h_0=0$, giving $f(Y)=w_0-1+(2b/x)Y$.
\end{proposition}
\pf $(r^2AX')'=0$ gives $r^2AX'=x$. Then $(r^2AY')'=r^2A(X')^2=x^2\chi'$ gives $r^2AY'=c_Y+x^2\chi$. $\Box V=0$ gives $V$. The first integral of the $U$ equation is $r^2A(U'+2VX')=c_U$. Substituting gives Eq.~\eqref{eq:Qval}. For affine $f=f_0+f_1(Y-Y_c)$, $W'=\chi'[(c_U-2xV_c-2xb\chi)+f_1(c_Y+x^2\chi)]$ vanishes iff $f_1=2b/x$ and $c_U-2xV_c+f_1c_Y=0$; combined with $K_{rr}=0$ this yields $bc_Y=x^2V_c$, $c_U=0$. The mapping to Lemma~\ref{lem:stealth} follows by expanding $H=\chi+h_0$. \eop

A direct check of the zero-shift member uses $\Box\chi=0$ and $\Box(\chi^2/2)=-A\chi'^2$. Consequently, for $X=x\chi$, $Y=x^2\chi^2/2$, $V=b\chi$, and $U=-bx\chi^2$, one obtains $\Box Y=-Ax^2\chi'^2=(\nabla X)^2$ and $\Box U=2bxA\chi'^2=-2\nabla_\mu(V\nabla^\mu X)$. The radial kinetic term is the only potentially nonzero component and reduces to
\begin{equation}
K_{rr}=U'X'+VX'^2+V'Y'=(-2+1+1)\,bx^2\chi\chi'^2=0.
\end{equation}

The static auxiliary solutions have several further properties. (1) The constant $X_c$ is a homogeneous mode; setting it to zero is a normalization, not a consequence of the field equation.

(2) $x=0$ must be treated separately: $K_{rr}=bc_Y\chi'^2$, $W'=(c_U+f_Yc_Y)\chi'$. If $W'=0$, which for $c_Y\neq0$ requires $f$ to be affine on the range of $Y$ with $f_Y=-c_U/c_Y$, the metric equations give $\kappa^2T^\mu{}_\nu=\tfrac12AK_{rr}\,{\rm diag}(1,-1,1,1)$. For $x=0$, the relation $Y=Y_c+c_Y\chi$ can be inverted on each branch if $c_Y\neq0$. If $c_Y=0$, $Y$ is constant. For $bc_Y\neq0$ this is the stress tensor of the massless scalar $\varphi=\sqrt{|bc_Y|}\,\chi/\kappa$ with $S_{\rm m}=\frac{\epsilon}{2}\int d^4x\sqrt{-g}\,\nabla_\mu\varphi\nabla^\mu\varphi$ and $\epsilon={\rm sgn}(bc_Y)$, canonical for $bc_Y>0$ and phantom for $bc_Y<0$; its field equation holds because $\Box\chi=0$. For $bc_Y=0$, $T_{\mu\nu}=0$. For $bc_Y\neq0$, the invariant trace $T^\mu{}_\mu=bc_Y/[\kappa^2r^3(r-2M)]$ diverges at $r=2M$, so the divergence is not an artifact of the coordinates (cf.\ Sec.~\ref{sec:EF}). For $bc_Y>0$ this is the static case $H=\chi$ of Corollary~\ref{cor:screened}(b), or of its affine extension, on any domain where $f$ satisfies the corresponding hypotheses, up to the constant shifts $X_c$ and $V_c$, which drop out of the equations when $x=0$.

(3) For \emph{non-affine} $f$ other vacuum branches exist; e.g.\ on the exterior with $c_Y=0$, $c_U=xV_c$, one finds $f_Y=2b/x+V_c/(x\chi)$, i.e.\ $f$ contains a $\sqrt{Y-Y_c}$ term.

(4) With $c_Y=V_c=0$, Eq.~\eqref{eq:Qval} gives $K_{rr}=xc_U\chi'^2$; hence, for $x\neq0$, $K_{\mu\nu}=0$ requires $c_U=0$, and $T_{\mu\nu}=0$ requires in addition $f_Y=2b/x$. This is the member $h_0=0$ of the stealth family, for which $T_{\mu\nu}=0$ in spite of the nonzero auxiliary profiles.

(5) In the stealth family of Lemma~\ref{lem:stealth}, the distortion function is affine in $Y$ although $Y$ is quadratic in $\chi$. Since $R=0$, $\Box V=0$ is independent of $f$: $V=f_YX$ is \emph{not} imposed, which is precisely why these homogeneous branches must be tested against the Green-function prescription (Prop.~\ref{prop:retarded}).

(6) For the distortion function of Ref.~\cite{DeserWoodard2019}, $f=f_Y=0$ on any radial interval on which $Y<0$, so $W'=U'$. In vacuum this forces $b=V_c=c_U=0$ for $x\neq0$, which is the static realization of the construction in Corollary~\ref{cor:screened}(a), and $c_U=bc_Y=0$ for $x=0$. With $x=c_U=0$, $b,c_Y>0$ and $Y_c\le0$, the scalar source in point~(2) above exists on the whole exterior although $\chi$ is unbounded there: the boundedness of $H$ assumed in Corollary~\ref{cor:screened} is only sufficient, and here it suffices that $c_Y\chi$ be bounded above, since $\chi<0$ for all $r>2M$ gives $Y=Y_c+c_Y\chi<0$.

\begin{figure*}[t]
\centering
\includegraphics[width=\textwidth,height=0.62\textheight,keepaspectratio]{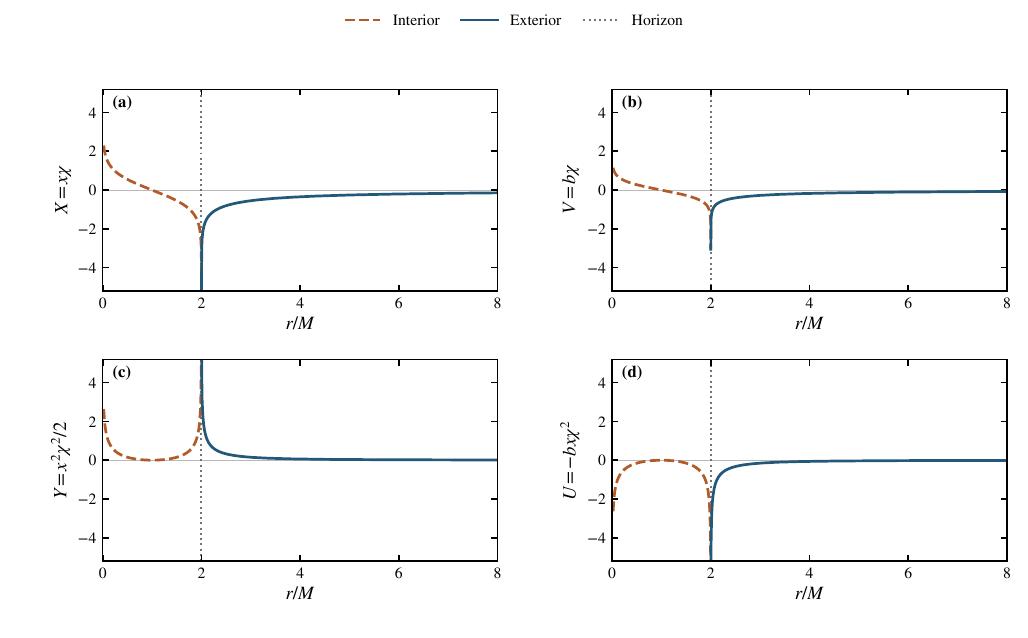}
\caption{Exact radial auxiliary profiles for $M=1$, $x=1$, $b=1/2$ and $X_c=Y_c=V_c=U_c=c_Y=c_U=0$, corresponding to the member $h_0=0$ of Proposition~\ref{prop:staticaux}, a stealth solution for $f_Y=2b/x=1$. Interior (orange dashed) and exterior (blue solid) are separate real branches of $\chi=(2M)^{-1}\ln|1-2M/r|$. Clipping of the vertical axis does not regularize the logarithmic or squared-logarithmic divergence at $r=2M$.}
\label{fig:fields}
\end{figure*}

\section{Horizon regularity in ingoing EF coordinates}
\label{sec:EF}
\subsection{Chart and radial first integral}
With $r_*=r+2M\ln|(r-2M)/2M|$ (on each side) and $v=t+r_*$,
\begin{equation}
ds^2=A\,dv^2-2\,dv\,dr-r^2d\Omega^2,\label{eq:efmetric}
\end{equation}
with $g^{vv}=0$, $g^{vr}=-1$, $g^{rr}=-A$, $\sqrt{-g}=r^2\sin\theta$: nondegenerate at $r=2M$. For spherical $F(v,r)$,
\begin{equation}
\Box F=-2F_{,vr}-\tfrac2rF_{,v}-\tfrac1{r^2}\partial_r(r^2AF_{,r}).\label{eq:EFbox}
\end{equation}
For $F=F(r)$ and $\Box F=S(r)$ one has
\begin{equation}
(r^2AF')'=-r^2S .\label{eq:EFsourceflux}
\end{equation}
With $J=r^2AF'$,
\begin{equation}
J(r)=C_h-\int_{2M}^rs^2S(s)\,ds .\label{eq:EFflux}
\end{equation}
If $F\in C^1$ through $2M$ and $S$ is continuous, $J(2M)=0$, so $C_h=0$ and
\begin{equation}
F'(r)=-\frac{\int_{2M}^rs^2S(s)\,ds}{r(r-2M)},\qquad F'(2M)=-2M\,S(2M).\label{eq:EFregular}
\end{equation}
(The integral is oriented; for $r<2M$ its sign follows from the limits.) A nonzero smooth source can thus support a nonconstant regular radial field. For $S=0$,
\begin{align}
F_{\rm out}&=F_++\tfrac{C_+}{2M}\ln\tfrac{r-2M}{r},& F_{\rm in}&=F_-+\tfrac{C_-}{2M}\ln\tfrac{2M-r}{r},
\end{align}
and a finite horizon limit forces $C_\pm=0$; continuity then forces $F_+=F_-$. No coordinate change cancels a divergence of the scalar itself. Invariantly, for $F'=C/(r^2A)$,
\begin{equation}
(\nabla F)^2=-\frac{C^2}{r^4A}\sim-\frac{C^2}{(2M)^3(r-2M)},\label{eq:invdiv}
\end{equation}
which diverges for $C\neq0$.

\subsection{No-go theorems}
\begin{theorem}[static homogeneous scalar]\label{thm:static}
Let $A$ be $C^2$ near a simple positive root $r_h$ and $X=X(r)$ solve $(r^2AX')'=0$. If $X$ is bounded near $r_h$ then $X$ is constant on that connected static branch.
\end{theorem}
\pf Integrating the radial wave equation once gives $r^2AX'=C$. A simple horizon satisfies $A(r)=A'(r_h)(r-r_h)+O((r-r_h)^2)$, with $A'(r_h)\neq0$. Thus, for $C\neq0$,
\begin{equation}
X'=\frac{C}{r_h^2A'(r_h)}\,\frac1{r-r_h}+O(1),
\end{equation}
and integration yields
\begin{equation}
X=\frac{C}{r_h^2A'(r_h)}\ln|r-r_h|+O(1).
\end{equation}
This contradicts boundedness. Therefore $C=0$, so $X'=0$ on the connected branch. \eop

\begin{theorem}[multi-horizon obstruction]\label{thm:two}
Let $ds^2=A\,dt^2-A^{-1}dr^2-r^2d\Omega^2$ with two simple positive roots $r_-<r_+$ and $A<0$ on $(r_-,r_+)$ (as in Reissner--Nordstr\"om \cite{Reissner1916,Nordstrom1918}). If real $C^1$ radial $X,Y$ satisfy $(r^2AY')'=r^2A(X')^2$ and $Y$ has bounded first derivative at both horizons, then $X'=0$ and $Y'=0$ on $(r_-,r_+)$.
\end{theorem}
\pf Define $J_Y=r^2AY'$. Because $Y'$ is bounded and $A$ vanishes at each simple horizon, $J_Y(r_-)=J_Y(r_+)=0$. Integrating the equation for $Y$ gives
\begin{equation}
0=\int_{r_-}^{r_+}r^2A(X')^2\,dr.
\end{equation}
Since $r^2>0$ and $A<0$ throughout the interval, the integrand is nonpositive and is strictly negative wherever $X'\neq0$. Continuity of $X'$ therefore forces $X'=0$ everywhere on $(r_-,r_+)$. The equation for $Y$ then gives $J_Y'=0$, hence $J_Y\equiv J_Y(r_-)=0$ and, since $A\neq0$ on $(r_-,r_+)$, $Y'=0$ there. \eop

\subsection{Static horizon-regularity theorem for the localized DW system}
\begin{theorem}[static radial obstruction]\label{thm:DW}
Let $M>0$ and $\mathcal I\subset(0,\infty)$ a connected open interval containing $2M$, equipped with the metric~\eqref{eq:efmetric}. Let $X,Y,U,V$ be real, spherically symmetric, $v$-independent, of class $C^1$ on $\mathcal I$ and $C^2$ on $\mathcal I\setminus\{2M\}$, and satisfy Eqs.~\eqref{eq:aux1}--\eqref{eq:aux2} on $\mathcal I\setminus\{2M\}$, let $f$ be differentiable at the attained values of $Y$ (as is the distortion function of Ref.~\cite{DeserWoodard2019}), and let Eq.~\eqref{eq:grav} hold on exact Schwarzschild for $r\neq2M$, with $T_{\mu\nu}$ continuous across the horizon. Then $X,Y,U,V$ are constant on $\mathcal I$ and $T_{\mu\nu}=0$ on $\mathcal I$.
\end{theorem}
\pf $R=0\Rightarrow\Box X=0$ for $r\neq2M$; Eq.~\eqref{eq:EFsourceflux} above with $S=0$ gives $r^2AX'=C_X$ on each side, and $X\in C^1$ at $2M$ forces $C_X=0$ on both sides; so $X=X_0$ (continuity). Then, by the same argument, $(\nabla X)^2=0\Rightarrow\Box Y=0\Rightarrow Y=Y_0$; $Rf_Y=0\Rightarrow V=V_0$; $\nabla X=0$ makes the source term in the equation for $U$ vanish, so $U=U_0$. Hence $W$ is constant, $K_{\mu\nu}=0$, and Eq.~\eqref{eq:grav} gives $T_{\mu\nu}=0$ for $r\neq2M$. By continuity of $T_{\mu\nu}$, the result extends to $r=2M$. \eop

\begin{corollary}[no nonzero-flux gluing]
Within the static radial localized DW system no branch with nonzero homogeneous flux $C_h$ in Eq.~\eqref{eq:EFflux}, for a source $S$ continuous at $r=2M$, can be extended as a $C^1$ scalar across the future horizon; in particular $U=U_0+U_1\chi$ with $U_1\neq0$ is excluded.
\end{corollary}
\pf If a solution of $\Box F=S$, with $S$ continuous at $r=2M$, is $C^1$ there, Eq.~\eqref{eq:EFflux} gives $C_h=J(2M)=0$. For $U=U_0+U_1\chi$ the source vanishes and $J=U_1$. \eop

The static radial obstruction uses horizon regularity and the localized auxiliary equations on a fixed Ricci-flat metric. The hypotheses thus differ from those of static scalar no-hair theorems for self-gravitating matter in general relativity~\cite{Bekenstein1995}. It constrains only the \emph{total} material stress tensor: by itself it does not force each matter field, such as the Maxwell field or the scalar of the model of Sec.~\ref{sec:matter}, to be trivial, nor does it show that regular configurations with nontrivial, mutually canceling matter stresses exist. It does not apply to time-dependent $X,Y,U,V$, and it is not a universal statement that matter must diverge at the horizon. Admissibility in the original nonlocal theory additionally requires the prescribed boundary conditions (Prop.~\ref{prop:retarded}).
\section{Static scalar--magnetic reconstruction}
\label{sec:matter}
\subsection{Algebraic reconstruction}
Take $X=Y=V=0$, $f(0)=f_0$ with finite $f_Y(0)$, $U=U_0+U_1\chi$ ($\Box U=0$, $K_{\mu\nu}=0$); this is the Hessian source of Lemma~\ref{lem:hess} with $H=\chi$, and for the distortion function of Ref.~\cite{DeserWoodard2019} $f_0=0$. Eq.~\eqref{eq:grav} reduces to $D^\mu{}_\nu=\kappa^2T^\mu{}_\nu$ with $W'=U_1/(r^2A)$; Eqs.~\eqref{eq:Dgen} give
\begin{equation}
D^t{}_t=\frac{U_1M}{r^4A},\quad D^\theta{}_\theta=\frac{U_1}{r^3},\quad D^r{}_r=-\frac{U_1M}{r^4A}-\frac{2U_1}{r^3}.\label{eq:Dt}
\end{equation}
The trace vanishes but $D^\mu{}_\nu\neq0$ for $U_1\neq0$. The matter sector is
\begin{equation}\label{eq:fullmat}
\begin{aligned}
S_{\rm m}={}&\int d^4x\sqrt{-g}\,\bigl[\tfrac12\epsilon(\varphi)(\nabla\varphi)^2\\
&-\mathcal V(\varphi)-\tfrac14h(\varphi)F_{\mu\nu}F^{\mu\nu}\bigr],
\end{aligned}
\end{equation}
with $\epsilon(\varphi)$ a variable kinetic coupling (negative in phantom regions), $F=d\mathcal A$ (locally) a linear Maxwell field with scalar-dependent kinetic function $h(\varphi)$. Its stress tensor is
\begin{equation}
T_{\mu\nu}=\epsilon\,\partial_\mu\varphi\partial_\nu\varphi-g_{\mu\nu}\bigl[\tfrac12\epsilon(\nabla\varphi)^2-\mathcal V-\tfrac14hF^2\bigr]-hF_{\mu\lambda}F_\nu{}^\lambda.\label{eq:Tgen}
\end{equation}
For radial $\varphi$ and $F_{\theta\phi}=q_m\sin\theta$ ($F^2=2q_m^2/r^4$, $q_m\neq0$; since $\int_{S^2}F=4\pi q_m\neq0$, no smooth potential $\mathcal A$ exists on the whole sphere),
\begin{align}
T^t{}_t&=\tfrac12\epsilon A\varphi'^2+\mathcal V+\tfrac{hq_m^2}{2r^4},\nonumber\\
T^r{}_r&=-\tfrac12\epsilon A\varphi'^2+\mathcal V+\tfrac{hq_m^2}{2r^4},\label{eq:Tcomp}\\
T^\theta{}_\theta&=\tfrac12\epsilon A\varphi'^2+\mathcal V-\tfrac{hq_m^2}{2r^4}.\nonumber
\end{align}
Matching to Eqs.~\eqref{eq:Dt} ($T^t{}_t-T^r{}_r$, $T^t{}_t-T^\theta{}_\theta$ and $T^t{}_t+T^r{}_r$ respectively) yields
\begin{align}
\epsilon\varphi'^2&=\frac{2U_1(r-M)}{\kappa^2r^4A^2},\quad h=\frac{U_1(3M-r)}{\kappa^2q_m^2A},\nonumber\\
\mathcal V&=-\frac{U_1(r-M)}{2\kappa^2r^4A}.\label{eq:recon}
\end{align}
(The second relation is Eq.~\eqref{eq:master0}; in particular $h$ vanishes at $r=3M$, where $\rho_{\rm m}+p_t=T^t{}_t-T^\theta{}_\theta=0$, as required in Sec.~\ref{sec:static}.) We now prescribe the bounded monotone profile, with constant $r_0>0$,
\begin{equation}
\begin{aligned}\varphi&=\frac1\kappa\arctan\frac r{r_0},\\ \varphi'&=\frac{r_0}{\kappa(r^2+r_0^2)},\\ \mathcal R(\varphi)&=r_0\tan(\kappa\varphi),\end{aligned}
\end{equation}
so that the couplings are genuine functions of $\varphi$ with $r=\mathcal R(\varphi)$:
\begin{align}
\epsilon&=\frac{2U_1}{r_0^2}\frac{(\mathcal R-M)(\mathcal R^2+r_0^2)^2}{\mathcal R^2(\mathcal R-2M)^2},\nonumber\\
h&=\frac{U_1\mathcal R(3M-\mathcal R)}{\kappa^2q_m^2(\mathcal R-2M)},\label{eq:explicit}\\
\mathcal V&=-\frac{U_1(\mathcal R-M)}{2\kappa^2\mathcal R^3(\mathcal R-2M)}.\nonumber
\end{align}
Here $\epsilon$ vanishes at $\varphi_M=\kappa^{-1}\arctan(M/r_0)$ and the horizon sits at $\varphi_h=\kappa^{-1}\arctan(2M/r_0)$.

\subsection{Variational consistency}
\begin{proposition}\label{prop:variational}
On each of the two real branches, the configuration (exact Schwarzschild, $X=Y=V=0$, $U=U_0+U_1\chi$, $\varphi=\kappa^{-1}\arctan(r/r_0)$, $F_{\theta\phi}=q_m\sin\theta$) with couplings~\eqref{eq:explicit} solves the complete localized system: the metric equations, the Maxwell equation $\nabla_\mu(hF^{\mu\nu})=0$, and the scalar equation
\begin{equation}
\epsilon\Box\varphi+\tfrac12\epsilon_{,\varphi}(\nabla\varphi)^2+\mathcal V_{,\varphi}+\tfrac14h_{,\varphi}F^2=0.\label{eq:variableEOM}
\end{equation}
\end{proposition}
\pf The components~\eqref{eq:Tcomp} were derived from the action stress tensor~\eqref{eq:Tgen}, with the sign convention of Eq.~\eqref{eq:grav}, so the metric equations hold by construction. $\sqrt{-g}\,hF^{\theta\phi}=hq_m/r^2$ is independent of $\theta$, so the Maxwell equation holds. Diffeomorphism invariance of $S_{\rm m}$ gives off-shell $\nabla^\mu T_{\mu\nu}=E_\varphi\partial_\nu\varphi-F_{\nu\lambda}\nabla_\mu(hF^{\mu\lambda})$, where $E_\varphi$ is the left side of Eq.~\eqref{eq:variableEOM}. Since $T_{\mu\nu}=D_{\mu\nu}/\kappa^2$ and $\nabla^\mu D_{\mu\nu}=\nabla_\nu\Box W-\Box\nabla_\nu W=-R_{\nu\rho}\nabla^\rho W=0$, the $\nu=r$ component gives $E_\varphi\varphi'=0$ with $\varphi'>0$, hence $E_\varphi=0$. (We also verified this by direct substitution with computer algebra.) \eop

\noindent The \emph{additional term} $\tfrac12\epsilon_{,\varphi}(\nabla\varphi)^2$ in Eq.~\eqref{eq:variableEOM} is indispensable for variable $\epsilon$.

For a nonzero flux $U_1$, the variational proof requires (i) $\varphi'\neq0$, true for all $r>0$ for the arctangent profile, and (ii) that $\epsilon,h,\mathcal V$ be differentiable functions of $\varphi$, true on each branch separately but \emph{not} at $\varphi_h$ ($r=2M$), where $\epsilon$ has a double pole and $h,\mathcal V$ simple poles (Prop.~\ref{prop:sing}). At $r=M$ one has $\epsilon=0$: this is a zero, not a divergence; the identity $E_\varphi\varphi'=0$ involves no division by $\epsilon$, so Eq.~\eqref{eq:variableEOM} still holds there, although it degenerates (the $\epsilon\Box\varphi$ term drops out). Likewise, $h=0$ at $r=3M$: the Maxwell equation, $h\nabla_\mu F^{\mu\nu}+h_{,\varphi}\nabla_\mu\varphi F^{\mu\nu}=0$, still holds there, but its principal part degenerates, so the electromagnetic sector is degenerate on that sphere; this degeneracy does not invalidate the solution. The configuration is therefore \emph{not} regular matter crossing the horizon.

\subsection{Exterior and interior branches}
On the exterior branch, $r>2M$ and $A>0$. With $\chi_{\rm out}=(2M)^{-1}\ln\frac{r-2M}{r}$, the couplings become
\begin{align}
\epsilon_{\rm out}&=\frac{2U_1(r-M)(r^2+r_0^2)^2}{r_0^2r^2(r-2M)^2},\nonumber\\
h_{\rm out}&=\frac{U_1r(3M-r)}{\kappa^2q_m^2(r-2M)},\label{eq:outside}\\
\mathcal V_{\rm out}&=-\frac{U_1(r-M)}{2\kappa^2r^3(r-2M)}.\nonumber
\end{align}
For $U_1>0$, $\epsilon_{\rm out}>0$, and $h_{\rm out}>0$ only on $2M<r<3M$. The null energy condition for this branch is analyzed in Prop.~\ref{prop:nec}(a): for every $U_1\neq0$ it is violated somewhere in the exterior.

\begin{figure}[t]
\centering
\includegraphics[width=\columnwidth,height=0.55\textheight,keepaspectratio]{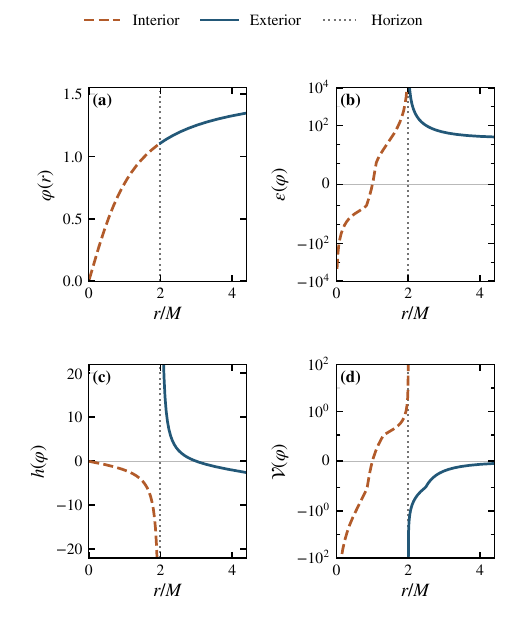}
\caption{Signed interior (dashed) and exterior (solid) branches for $M=U_1=q_m=\kappa^2=1$ and $\varphi=\kappa^{-1}\arctan(r/r_0)$, with $r_0=1$: the profile $\varphi(r)$ and $\epsilon(\varphi)$, $h(\varphi)$, $\mathcal V(\varphi)$. Panels (b) and (d) use symmetric logarithmic vertical scales to display both signs of the kinetic coupling and scalar potential, respectively. The displayed ranges are limited near singular endpoints for legibility; this does not regularize the fields. See also Fig.~\ref{fig:modh}.}
\label{fig:branches}
\end{figure}

\begin{figure}[t]
\centering
\includegraphics[width=\columnwidth,keepaspectratio]{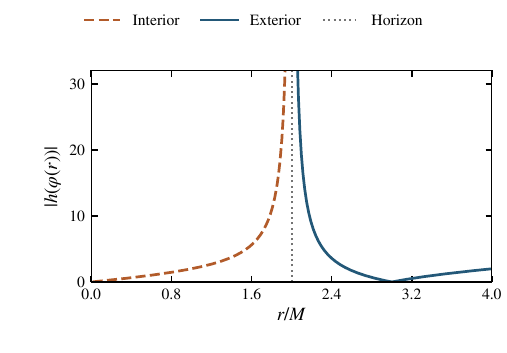}
\caption{Absolute Maxwell coupling $|h|$ on the two branches, for the parameters of Fig.~\ref{fig:branches}. The magnitude diverges on both sides of the horizon; the signed $h$ has opposite limits (Fig.~\ref{fig:branches}).}
\label{fig:modh}
\end{figure}

On the interior branch, $0<r<2M$ and $A<0$. With $\chi_{\rm in}=(2M)^{-1}\ln\frac{2M-r}{r}$, the couplings become
\begin{align}
\epsilon_{\rm in}&=\frac{2U_1(r-M)(r^2+r_0^2)^2}{r_0^2r^2(2M-r)^2},\nonumber\\
h_{\rm in}&=-\frac{U_1r(3M-r)}{\kappa^2q_m^2(2M-r)},\label{eq:inside}\\
\mathcal V_{\rm in}&=\frac{U_1(r-M)}{2\kappa^2r^3(2M-r)}.\nonumber
\end{align}
For $U_1>0$, $\epsilon_{\rm in}<0$ on $0<r<M$ and $>0$ on $M<r<2M$; $h_{\rm in}<0$ throughout. The signed $h$ diverges with opposite signs on the two sides of $r=2M$, while $|h|\to+\infty$ on both (Figs.~\ref{fig:branches},~\ref{fig:modh}). Interior continuation is not the modulus of an exterior expression. The auxiliary field $U$, the couplings and the matter invariants diverge at $r=2M$, although the geometry is regular there (the Kretschmann scalar equals $3/(4M^4)$). These divergences exclude a regular extension across the horizon; a distributional gluing of the two branches, with junction conditions of the type of Ref.~\cite{Israel1966}, would require a separate analysis whose consistency has not been established.

\emph{Numerical example} ($M=U_1=q_m=\kappa=r_0=1$): at $r=5/2$, $\epsilon=2(\tfrac32)(\tfrac{29}4)^2/[\tfrac{25}4(\tfrac12)^2]>0$ and $h=5/2>0$; at $r=3/2$, $\epsilon>0$ but $h=-9/2<0$.

\subsection{Singularity of the reconstruction}
\begin{proposition}\label{prop:sing}
In the setting above with $U_1\neq0$ and $\delta=r-2M\to0$:
\begin{enumerate}
\item[(i)] $U=\frac{U_1}{2M}\ln|\delta|+O(1)$ and $(\nabla U)^2=-\frac{U_1^2}{8M^3\delta}+O(1)$;
\item[(ii)] $\epsilon=\frac{U_1(4M^2+r_0^2)^2}{2r_0^2M\delta^2}+O(\delta^{-1})$, $h=\frac{2U_1M^2}{\kappa^2q_m^2\delta}+O(1)$, $\mathcal V=-\frac{U_1}{16\kappa^2M^2\delta}+O(1)$, as functions of the finite value $\varphi_h$; since $\varphi-\varphi_h=\varphi'_h\delta+O(\delta^2)$ with $\varphi'_h=r_0/[\kappa(4M^2+r_0^2)]\neq0$, $\epsilon(\varphi)=\frac{U_1}{2\kappa^2M(\varphi-\varphi_h)^2}+O\bigl((\varphi-\varphi_h)^{-1}\bigr)$, and $h(\varphi)$, $\mathcal V(\varphi)$ have simple poles at $\varphi_h$, although $\varphi$ itself is finite there;
\item[(iii)] $T^t{}_t=\frac{U_1}{8\kappa^2M^2\delta}+O(1)$, $T^r{}_r=-\frac{U_1}{8\kappa^2M^2\delta}+O(1)$ and $T^\mu{}_\nu T^\nu{}_\mu\simeq\frac{U_1^2}{32\kappa^4M^4\delta^2}$;
\item[(iv)] $h$ changes sign across $r_h$ while $|h|\to\infty$ on both sides.
\end{enumerate}
Hence no horizon-regular extension of this nonzero-flux reconstruction has finite auxiliary and coupling functions. Conversely, boundedness of $U$ forces $U_1=0$ and then $T_{\mu\nu}=0$.
\end{proposition}
\pf Expand $A=\delta/2M+O(\delta^2)$ in Eqs.~\eqref{eq:Dt}, \eqref{eq:explicit} with $\varphi'_h=r_0/[\kappa(4M^2+r_0^2)]\neq0$ finite. \eop

The reconstruction requires a variable Maxwell coupling $h(\varphi)$. The solution is a local solution on each branch, not a regular black-hole matter configuration across $r=2M$ (examples that modify the geometry itself include regular black holes and black bounces in general relativity~\cite{Bardeen1968,Bronnikov2001,SimpsonVisser2019,JuniorDyonic2025}, coincident $f(\mathbb{Q})$ and $f(\mathbb{Q},\mathbb{B}_Q)$ gravity~\cite{Junior2023,Junior2024}, and conformal Killing gravity~\cite{JuniorCKG2024}). A nonzero flux $U_1$ in the homogeneous solution of $\Box U=0$ is excluded by the strict retarded prescription (Prop.~\ref{prop:retarded}). The zero-flux branch ($U_1=0$) is regular, but Eqs.~\eqref{eq:recon} then give $\epsilon=h=\mathcal V=0$: the matter action degenerates completely and, although $\varphi$ and $F_{\theta\phi}$ may remain nontrivial, they do not contribute to the stress tensor, $T_{\mu\nu}=0$. Within this reconstruction, a nonzero $T_{\mu\nu}$ therefore requires auxiliary fields and couplings that diverge at the horizon (Prop.~\ref{prop:sing}).
\section{Time-dependent fields in the EF chart}
\label{sec:dyn}
\subsection{Complete spherical system}
For spherical $F(v,r),H(v,r)$ let $\mathcal DF=-2F_{vr}-\frac2rF_v-\frac1{r^2}(r^2AF_r)_r$ and $\mathcal P(F,H)=-F_vH_r-F_rH_v-AF_rH_r$. On Schwarzschild,
\begin{align}
\mathcal DX&=0,&\mathcal DV&=0,\nonumber\\
\mathcal DY&=\mathcal P(X,X),&\mathcal DU&=-2\{\mathcal P(V,X)+V\mathcal DX\},\label{eq:EFsys}
\end{align}
with $K_{vv}=U_vX_v+VX_v^2+V_vY_v$, $K_{rr}=U_rX_r+VX_r^2+V_rY_r$, $K_{vr}=\tfrac12(U_vX_r+U_rX_v)+VX_vX_r+\tfrac12(V_vY_r+V_rY_v)$, $K=-2K_{vr}-AK_{rr}$ (angular components vanish), and
\begin{equation}
\kappa^2T_{\mu\nu}=(g_{\mu\nu}\mathcal DW-\nabla_\mu\nabla_\nu W)+K_{\mu\nu}-\tfrac12g_{\mu\nu}K.\label{eq:EFmatterexact}
\end{equation}
This is a reconstruction identity, not a substitute for a matter action.

\subsection{Horizon-regular nonstationary modes}
\begin{equation}
H(v,r)=v-r-2M\ln\frac r{2M},\qquad\mathcal DH=0.\label{eq:Hdef}
\end{equation}
($H_v=1$, $H_r=-1-2M/r$, $H_{vr}=0$, $r^2AH_r=-(r^2-4M^2)$.) In the exterior, $H=t+4M^2\chi$ is the future-horizon-regular scalar profile derived by Jacobson for a slowly varying asymptotic scalar~\cite{Jacobson1999}, subsequently used to study time-dependent scalar hair~\cite{HorbatschBurgess2012}. Here it serves as a harmonic input for exact auxiliary and material configurations on the fixed metric. Unlike $\ln|1-2M/r|$, $H$ is smooth at $r=2M$ (but not bounded as $v\to\pm\infty$ or $r\to0$).

\emph{Stealth family.} By Lemma~\ref{lem:stealth}, Eq.~\eqref{eq:stealth} with this $H$ solves all localized equations with $T_{\mu\nu}=0$ and four fields smooth across the future horizon, for $f$ affine, with slope $2b/x$, on the range of $Y$; since $H$ takes every real value as $v$ varies at fixed $r>0$, this range is exactly $[Y_0,\infty)$ on the whole chart. For the distortion function of Ref.~\cite{DeserWoodard2019}, the analogous configurations are those of Corollary~\ref{cor:screened}(a), on domains where $H$ is bounded, such as neighborhoods of a compact segment of the future horizon. This is a nonstationary stealth solution: regular nonzero auxiliary fields with vanishing total material stress tensor.

\emph{Nonzero source.} By Lemma~\ref{lem:hess}, for any $f$ with finite $f(0)$ and $f_Y(0)$, in particular the distortion function of Ref.~\cite{DeserWoodard2019}, $X=Y=V=0$, $U=U_0+U_1H$ gives $T_{\mu\nu}=-(U_1/\kappa^2)\nabla_\mu\nabla_\nu H$, smooth at the future horizon, with independent components
\begin{align}
\nabla_v\nabla_vH&=-\frac{4M^3}{r^4},&\nabla_v\nabla_rH&=-\frac M{r^2}\Bigl(1+\frac{2M}r\Bigr),\nonumber\\
\nabla_r\nabla_rH&=\frac{2M}{r^2},&\nabla_\theta\nabla_\theta H&=\frac{4M^2}r,\label{eq:hessEF}
\end{align}
and $\nabla_\phi\nabla_\phi H=\sin^2\theta\nabla_\theta\nabla_\theta H$. (From the EF Christoffels $\Gamma^v{}_{vv}=\tfrac12A'$, $\Gamma^r{}_{vv}=\tfrac12AA'$, $\Gamma^r{}_{vr}=-\tfrac12A'$, $\Gamma^v{}_{\theta\theta}=-r$, $\Gamma^r{}_{\theta\theta}=-Ar$.) At $r=2M$: $H_v=1$, $H_r=-2$, and all components are finite.

\emph{Canonical source.} The same $H$ also realizes Corollary~\ref{cor:screened}(b): $X=0$, $Y=Y_0+aH$, $V=bH$ and $U=U_0$, with $ab>0$, give $T_{\mu\nu}=(ab/\kappa^2)[\nabla_\mu H\nabla_\nu H-\tfrac12g_{\mu\nu}(\nabla H)^2]$, the stress tensor of the canonical massless scalar $\varphi=\sqrt{ab}\,H/\kappa$, smooth across the future horizon. Since $(\nabla H)^2=(1+2M/r)(1+4M^2/r^2)>0$, $\nabla H$ is timelike for all $r>0$ and the source is a stiff fluid with four-velocity along $\nabla^\mu H$ and $\rho_{\rm m}=p=\frac{ab}{2\kappa^2}(1+\frac{2M}r)(1+\frac{4M^2}{r^2})$, so that $\rho_{\rm m}=p=2ab/\kappa^2$ on the horizon. It satisfies all the standard energy conditions: the violations found for the Hessian source (Prop.~\ref{prop:nec}) are not a general property of nonstationary solutions. For the distortion function of Ref.~\cite{DeserWoodard2019} the construction requires $Y<0$, which can be ensured on domains $\mathcal O$ where $aH$ is bounded above by choosing $Y_0<-\sup_{\mathcal O}(aH)$; for $f\equiv0$, or for a globally affine $f$ with $U=U_0-a\alpha H$ (Sec.~\ref{sec:model}), this restriction disappears.\par

\subsection{Realization by a two-scalar sigma model}
\label{sec:twofield}
A single scalar with $h(\varphi)$ cannot be assumed to reproduce a time-dependent source (the reconstructed couplings would have to depend on $(v,r)$ only through $\varphi$). In fact, the single-scalar model of Sec.~\ref{sec:matter}, with any couplings $\epsilon(\varphi)$, $\mathcal V(\varphi)$, $h(\varphi)$ and a magnetic field, cannot realize the Hessian source at the horizon: for every radial null vector $k$, $T_{\mu\nu}k^\mu k^\nu=\epsilon(\varphi)(k^\mu\nabla_\mu\varphi)^2$, so the contractions along the two radial null directions cannot have strictly opposite signs, whereas at $r=2M$, where $\partial_v$ and $\partial_r$ are null, the Hessian source has $T_{vv}=c/4M$ and $T_{rr}=-c/2M$, with $c=U_1/\kappa^2$, so that $T_{vv}T_{rr}=-c^2/8M^2<0$ for $c\neq0$. More general scalar theories are not excluded by this argument. We therefore use a covariant sigma model. Let $\Phi^A$ ($A=1,2$) be scalar fields with field-space metric $\mathcal G_{AB}(\Phi)$, potential $\mathcal V(\Phi)$, and a magnetic Maxwell field with \emph{constant} $h_0>0$:
\begin{equation}
\begin{split}
S_m=\int d^4x\sqrt{-g}\bigl[&\tfrac12\mathcal G_{AB}\nabla_\mu\Phi^A\nabla^\mu\Phi^B\\
&-\mathcal V(\Phi)-\tfrac{h_0}{4}F_{\mu\nu}F^{\mu\nu}\bigr],
\end{split}\label{eq:2scalaract}
\end{equation}
\begin{equation}
\begin{split}
T_{\mu\nu}={}&\mathcal G_{AB}\partial_\mu\Phi^A\partial_\nu\Phi^B-g_{\mu\nu}\bigl[\tfrac12\mathcal G_{AB}\partial_\rho\Phi^A\partial^\rho\Phi^B-\mathcal V\bigr]\\
&-h_0F_{\mu\lambda}F_\nu{}^\lambda+\tfrac{h_0}4g_{\mu\nu}F^2 .
\end{split}
\end{equation}
\begin{proposition}[sigma-model realization]\label{prop:sigma}
Let $g=g_{ab}dx^adx^b-r^2d\Omega^2$ with $x^a$ coordinates on the orbit space, and let $T_{\mu\nu}$ be a symmetric, sufficiently smooth, spherically symmetric conserved tensor with $T_{a\theta}=0$. Put $Q=h_0q_m^2$, $\Phi^A=x^A$, and
\begin{align}
\mathcal G_{ab}&=T_{ab}-g_{ab}\bigl(T^\theta{}_\theta+Q/r^4\bigr),\label{eq:Gab}\\
\mathcal V&=\tfrac12T^a{}_a-\tfrac{Q}{2r^4},\label{eq:Vab}
\end{align}
as functions of $\Phi^A$. Then the action stress tensor equals $T_{\mu\nu}$ and the field equations for $\Phi^A$ and the Maxwell field hold (the latter with $F_{\theta\phi}=q_m\sin\theta$). The magnetic stress contributes $T^{\rm em}_{ab}=g_{ab}Q/2r^4$, $T^{\rm em\,\theta}{}_\theta=-Q/2r^4$; for $q_m\neq0$ the Maxwell field does \emph{not} vanish, its contribution is canceled by $\mathcal G_{ab}$ and $\mathcal V$.
\end{proposition}
\pf With $\partial_\mu\Phi^A=\delta^A_\mu$ on the $(a)$-block, $S\equiv g^{ab}\mathcal G_{ab}$, $C\equiv\tfrac S2-\mathcal V$ one has $T_{ab}=\mathcal G_{ab}-g_{ab}C+g_{ab}Q/2r^4$ and $T^\theta{}_\theta=-C-Q/2r^4$; solving for $\mathcal G_{ab},\mathcal V$ gives Eqs.~\eqref{eq:Gab}--\eqref{eq:Vab}. The Noether identity $\nabla^\mu T_{\mu\nu}=-E_A\partial_\nu\Phi^A-F_{\nu\lambda}\nabla_\mu(h_0F^{\mu\lambda})$, where $E_A\equiv(-g)^{-1/2}\delta S_m/\delta\Phi^A$ (in Sec.~\ref{sec:matter}, $E_\varphi$ denotes the left side of Eq.~\eqref{eq:variableEOM}, i.e.\ $-(-g)^{-1/2}\delta S_{\rm m}/\delta\varphi$, hence the opposite sign there), with conserved $T$ and $\partial_b\Phi^A=\delta^A_b$ forces $E_A=0$ for $\nu=a$, since the Maxwell term vanishes for the monopole; no division by metric functions occurs, so the argument is valid at horizons, and the inverse of $\mathcal G_{AB}$, a symmetric matrix that need not be positive definite or nondegenerate, is never used. \eop

The choice $\Phi^A=x^A$ defines the scalar fields on the patch covered by the chosen coordinates. $\mathcal G_{AB}(\Phi)$ and $\mathcal V(\Phi)$ are well-defined functions of the field values because $\Phi^A$ is injective there. The ingoing EF chart covers regions I and II of $\mathcal M_K$ and the future horizon between them, and the Kruskal null chart $(\ku,\kv)$, $\ku\kv<1$, covers the whole orbit space of $\mathcal M_K$; but the closed-form $H_+$ sources of Sec.~\ref{sec:ksource} exist only on $\mathcal D_+$. Passing between charts amounts to an invertible field redefinition $\widetilde\Phi^A(\Phi)$, under which $\mathcal G_{AB}$ transforms as a tensor on field space and $\mathcal V$ as a scalar, leaving the action unchanged; for the same $T_{\mu\nu}$ and $Q$, the EF and Kruskal reconstructions are therefore equivalent on their common domain. What is not guaranteed is a smooth extension of the fields and couplings beyond the domain on which they are regular. For a source smooth on all of $\mathcal M_K$ (e.g.\ the Hessian source of $F_k^\pm$) the Kruskal null chart does give a realization on the whole of $\mathcal M_K$.

For the ingoing EF realization, take $T_{\mu\nu}=-c\nabla_\mu\nabla_\nu H$, $c=U_1/\kappa^2$, $\Phi^1=v$, $\Phi^2=r$ ($g_{vv}=A$, $g_{vr}=-1$, $g_{rr}=0$; below $\Phi_1\equiv\Phi^1$ and $\Phi_2\equiv\Phi^2$, to avoid confusion with powers). Substituting into Eqs.~\eqref{eq:hessEF}, \eqref{eq:Gab}, \eqref{eq:Vab} gives
\begin{align}
\mathcal G_{11}&=\frac{4cM^3}{\Phi_2^4}-A(\Phi_2)\Bigl(\frac{4cM^2}{\Phi_2^3}+\frac Q{\Phi_2^4}\Bigr),\nonumber\\
\mathcal G_{12}&=\frac{cM}{\Phi_2^2}\Bigl(1+\frac{6M}{\Phi_2}\Bigr)+\frac Q{\Phi_2^4},\label{eq:GEF}\\
\mathcal G_{22}&=-\frac{2cM}{\Phi_2^2},\qquad\mathcal V=-\frac{4cM^2}{\Phi_2^3}-\frac Q{2\Phi_2^4}.\nonumber
\end{align}
All are smooth for $\Phi_2=r>0$, independent of $\Phi_1=v$ (shift symmetry), and finite at $r=2M$. Thus, although $U$ and $\Phi^1=v$ depend on $v$, the reconstructed source is stationary, $\mathcal L_{\partial_v}T_{\mu\nu}=0$: nonstationary fields support a stationary matter distribution. This is an exact solution of the localized DW equations with a nonzero, variationally derived source, regular at the future horizon. Several limitations should nevertheless be noted: $\mathcal G_{22}<0$ for $U_1>0$, so the kinetic matrix is not positive definite (a ghost-free realization is not claimed); for either sign of $U_1$ it is indefinite at $r=2M$ (Prop.~\ref{prop:kinetic}), and the NEC is violated on the future horizon for every $U_1\neq0$ (Prop.~\ref{prop:nec}(b), where this $H$ appears as $H_+$); regularity at $r=0$ is not obtained; and $U=U_0+U_1H$ with $U_1\neq0$ is excluded by Prop.~\ref{prop:retarded}.

\emph{Check at the horizon.} The singularity of the static $\ln|1-2M/r|$ branch is not a universal obstruction to time-dependent solutions: all scalar polynomial invariants of $\nabla_\mu\nabla_\nu H$ are finite on $r=2M$ at finite $v$.

\section{Closed-form solutions in Kruskal coordinates}
\label{sec:kruskal}
The EF chart covers only the future horizon. The Kruskal chart \cite{Kruskal1960,Szekeres1960,Chandrasekhar1983} is analytic across both horizons and the bifurcation sphere. We pursue two goals separately: (A) \emph{explicit closed-form} solutions in terms of the Lambert function (Secs.~\ref{sec:kchart}--\ref{sec:ksource}); (B) solutions analytic across \emph{both} horizons, which exist and are unique per boost weight but for which we have a non-elementary confluent-Heun representation (Sec.~\ref{sec:both}).

\subsection{Chart, Lambert parametrization and wave operator}
\label{sec:kchart}
In the exterior, $T=\sqrt{\rho-1}\,e^{\rho/2}\sinh\frac t{4M}$, $Z=\sqrt{\rho-1}\,e^{\rho/2}\cosh\frac t{4M}$, $\rho=r/2M$. With $\ku=T-Z$, $\kv=T+Z$,
\begin{equation}
\begin{aligned}\ku\kv&=(1-\rho)e^{\rho},\\ ds^2&=\Xi(r)\,d\ku\,d\kv-r^2d\Omega^2,\\ \Xi&=\frac{32M^3}{r}e^{-r/2M}.\end{aligned}\label{eq:kruskal}
\end{equation}
The chart is $\ku\kv<1$ ($r>0$) and $\Xi>0$ is smooth. The areal radius follows by inverting the first equation with the real Lambert function~\cite{Corless1996}. Define
\begin{equation}
\begin{aligned}w&\equiv W_0\!\Bigl(-\frac{\ku\kv}{e}\Bigr),\\ r&=2M(1+w),\\ \Xi&=\frac{16M^2e^{-(1+w)}}{1+w},\end{aligned}\label{eq:lambert}
\end{equation}
where $W_0$ is the principal branch of the Lambert function ($W e^{W}=z$). Since $\ku\kv<1$ means $-\ku\kv/e>-1/e$, $w\in(-1,\infty)$ is a real-analytic function of $\ku\kv$ on the \emph{whole} chart ($w>0$ in regions I, III; $-1<w<0$ in II, IV). Thus every closed form below is explicit in $(\ku,\kv)$.

Region I: $\ku<0<\kv$, $\kv/(-\ku)=e^{t/2M}$; future horizon $\ku=0$; past horizon $\kv=0$; bifurcation sphere $\ku=\kv=0$; interior II: $\ku,\kv>0$. The EF coordinate is $\kv=e^{v/4M}$ (with $c_+=0$). The Killing field is $\partial_t=\frac1{4M}(\kv\partial_\kv-\ku\partial_\ku)$. We need
\begin{equation}
r_{,\ku}=-\frac\Xi{8M}\kv,\quad r_{,\kv}=-\frac\Xi{8M}\ku,\quad(\ln\Xi)_{,\ku}=\frac{(r+2M)\Xi}{16M^2r}\kv,
\end{equation}
and similarly for $(\ln\Xi)_{,\kv}$ with $\ku$.

The inverse metric has $g^{\ku\kv}=2/\Xi$ and $\sqrt{-g}=\Xi r^2\sin\theta/2$. For spherical $F$, the divergence formula gives
\begin{equation}
\begin{aligned}
\Box F
&=\frac{2}{\Xi r^2}
 \bigl[\partial_{\ku}(r^2F_{,\kv})+\partial_{\kv}(r^2F_{,\ku})\bigr]\\
&=\frac{4}{\Xi}F_{,\ku\kv}
 +\frac{4}{\Xi r}(r_{,\ku}F_{,\kv}+r_{,\kv}F_{,\ku}).
\end{aligned}
\end{equation}

Substituting the radius derivatives and writing $\Dil F=\ku F_{,\ku}+\kv F_{,\kv}$ gives the wave operator below. The Hessian follows from $\Gamma^\ku_{\ku\ku}=(\ln\Xi)_{,\ku}$, $\Gamma^\ku_{\theta\theta}=2rr_{,\kv}/\Xi$, their $\ku\leftrightarrow\kv$ counterparts, and $\Gamma^a_{\phi\phi}=\sin^2\theta\,\Gamma^a_{\theta\theta}$ for $a\in\{\ku,\kv\}$. The angular derivatives of $F$ vanish.
\begin{align}
\Box F&=\LL F\equiv\frac4\Xi F_{,\ku\kv}-\frac{\Dil F}{2Mr},\label{eq:Lkruskal}\\
\nabla_{\ku}\nabla_{\ku}F&=F_{,\ku\ku}-(\ln\Xi)_{,\ku}F_{,\ku},\quad\nabla_\ku\nabla_\kv F=F_{,\ku\kv},\nonumber\\
\nabla_\theta\nabla_\theta F&=\frac r{4M}\Dil F,\label{eq:hesskruskal}
\end{align}
The $\kv\kv$ component follows by interchanging $\ku$ and $\kv$ in the $\ku\ku$ component. For radial $F(r)$ the wave operator reduces to $-r^{-2}(r^2AF')'$, as in Eq.~\eqref{eq:box}.

\subsection{The complete system}
All four fields are functions of $(\ku,\kv)$. Equations~\eqref{eq:aux1}--\eqref{eq:aux2} on $R=0$ become
\begin{align}
&\LL X=0,\quad\LL V=0,\nonumber\\
&\LL Y=\frac4\Xi X_\ku X_\kv,\quad\LL U=-\frac4\Xi\bigl(V_\ku X_\kv+V_\kv X_\ku\bigr).\label{eq:kaux}
\end{align}
With $K_{\ku\ku}=U_\ku X_\ku+VX_\ku^2+V_\ku Y_\ku$ (and $\ku\leftrightarrow\kv$), $K_{\ku\kv}=\tfrac12(U_\ku X_\kv+U_\kv X_\ku)+VX_\ku X_\kv+\tfrac12(V_\ku Y_\kv+V_\kv Y_\ku)$, $K=\frac4\Xi K_{\ku\kv}$, the metric equation~\eqref{eq:grav} has the independent components
\begin{align}
\kappa^2T_{\ku\ku}&=-\nabla_\ku\nabla_\ku W+K_{\ku\ku},\quad(\ku\leftrightarrow\kv),\nonumber\\
\kappa^2T_{\ku\kv}&=W_{,\ku\kv}-\frac{\Xi}{4Mr}\Dil W,\label{eq:kmetric}\\
\kappa^2T^\theta{}_\theta&=\frac4\Xi W_{,\ku\kv}-\frac{\Dil W}{4Mr}-\frac2\Xi K_{\ku\kv}.\nonumber
\end{align}
Several structural properties follow from these equations: (1) \emph{triangular cascade}: $X,V$ are free homogeneous data, $Y$ and $U$ follow from wave equations with sources built from $X,V$. (2) $K_{\ku\kv}$ cancels in the $\ku\kv$ component. (3) By Prop.~\ref{prop:bianchi}, Eq.~\eqref{eq:kaux} makes any $T_{\mu\nu}$ obtained from Eq.~\eqref{eq:kmetric} conserved. (4) In vacuum, $W_{,\ku\kv}=\Xi\Dil W/(4Mr)$, $K_{\ku\kv}=\frac{3\Xi}{8Mr}\Dil W$, $K_{\ku\ku}=\nabla_\ku\nabla_\ku W$, $K_{\kv\kv}=\nabla_\kv\nabla_\kv W$; $W=$ const together with $K_{\mu\nu}=0$ is sufficient (Lemma~\ref{lem:stealth}), while $W=$ const alone is not, since Corollary~\ref{cor:screened}(b) and Theorem~\ref{thm:canonical} have constant $W$ and $T_{\mu\nu}\neq0$; $W=$ const is necessary in the static sector (Prop.~\ref{prop:master}); necessity in the time-dependent vacuum is not claimed.

\subsection{Closed-form harmonic functions}
\label{sec:kclosed}
\begin{proposition}[Harmonic functions]\label{prop:kclosed}
The following functions, with $w$ from Eq.~\eqref{eq:lambert}, are harmonic wherever defined:
\begin{align}
t&=2M\ln\Bigl|\frac\kv\ku\Bigr|,\nonumber\\
\chi&=\frac1{2M}\ln\Bigl|\frac{w}{1+w}\Bigr|,\label{eq:tchi}\\
H_+&=4M\ln\kv-2M\bigl[(1+w)+\ln(1+w)\bigr]\quad(\kv>0),\label{eq:Hplus}\\
H_-&=4M\ln|\ku|-2M\bigl[(1+w)+\ln(1+w)\bigr]\quad(\ku\neq0).\label{eq:Hminus}
\end{align}
$H_\pm=\pm t+4M^2\chi$. The function $H_+$ is real analytic on $\mathcal D_+=\{\kv>0,\ \ku\kv<1\}$ (regions I and II and the future horizon $\ku=0$), and diverges logarithmically only on $\kv=0$ and at $r=0$; $H_-$ is its mirror image on $\mathcal D_-=\{\ku<0,\ \ku\kv<1\}$.
\end{proposition}
\pf $t$ is the Killing time and $\chi$ is static with $(r^2A\chi')'=0$, so both are harmonic; Eq.~\eqref{eq:tchi} follows from $\kv/(-\ku)=e^{t/2M}$ and $\ln|\ku\kv|-1-w=\ln|w|$ (from $we^w=-\ku\kv/e$). For $H_+$: $\LL\ln\kv=-1/(2Mr)$ because $(\ln\kv)_{,\ku\kv}=0$ and $\Dil\ln\kv=1$, while for $P(r)=-r-2M\ln(r/2M)$ one finds $\Box P=-AP''-(A'+2A/r)P'=2/r$, so $\Box H_+=4M(-\tfrac1{2Mr})+\tfrac2r=0$. $H_-$ is analogous. Analyticity follows from analyticity of $w(\ku\kv)$ and $1+w>0$. \eop

\begin{table}[t]
\caption{Horizon regularity and analytic representation of harmonic modes. For $H_+$ ($H_-$) the entries refer to the segment $\kv>0$ of $\ku=0$ ($\ku<0$ of $\kv=0$); the bifurcation sphere is excluded, since $H_\pm$ diverge there.}
\label{tab:reg}
\footnotesize
\setlength{\tabcolsep}{3pt}
\renewcommand{\arraystretch}{1.17}
\begin{tabular}{lccc}
\toprule
Mode & $\ku=0$ & $\kv=0$ & Representation\\
\midrule
$\chi$ & sing. & sing. & Lambert $W$, log\\
$H_+$ & reg. & sing. & Lambert $W$, log\\
$H_-$ & sing. & reg. & Lambert $W$, log\\
$F_k^\pm$ ($k\ge1$) & reg. & reg. & confluent Heun\\
\bottomrule
\end{tabular}
\end{table}

\subsection{Closed-form stealth solution}
\label{sec:kstealthclosed}
\begin{theorem}[Kruskal stealth]\label{thm:kstealthclosed}
On $\mathcal D_+$, take $H_+$ from Eq.~\eqref{eq:Hplus}, and let $x\neq0$, $b$, $U_0$, $Y_0$, $f_0$ be constants. Then the fields
\begin{equation}
\begin{gathered}
X=xH_+,\quad V=bH_+,\\
Y=Y_0+\tfrac12x^2H_+^2,\\
U=U_0-bxH_+^2,\quad f(Y)=f_0+\tfrac{2b}{x}(Y-Y_0)
\end{gathered}\label{eq:kstealthclosed}
\end{equation}
are explicit real-analytic functions of $(\ku,\kv)$ through $\ln\kv$ and $w(\ku\kv)$, smooth on all of $\mathcal D_+$, in particular across the future horizon $\ku=0$. They solve Eqs.~\eqref{eq:kaux} and all metric equations on exact Schwarzschild with $K_{\mu\nu}=0$, $W=1+U_0+f_0$, $T_{\mu\nu}=0$.
\end{theorem}
\pf The function $H_+$ is harmonic on the stated Kruskal domain by Prop.~\ref{prop:kclosed}. Applying Lemma~\ref{lem:stealth} therefore satisfies all four auxiliary equations and makes $K_{\mu\nu}=0$ and $W$ constant. Since the Schwarzschild geometry is Ricci flat, the metric equation gives $T_{\mu\nu}=0$. The stated regularity follows because the auxiliary fields are polynomial functions of the smooth scalar $H_+$; it does not extend the solution beyond the domain on which $H_+$ is smooth. \eop

As a numerical check, substitution of the closed-form stealth fields into Eqs.~\eqref{eq:kaux}--\eqref{eq:kmetric} gives residuals below approximately $10^{-38}$ for the four auxiliary equations and the four independent metric components at four points in regions I and II and on $\ku=0$, using $40$-digit arithmetic.

\noindent The EF family of Sec.~\ref{sec:dyn} is recovered through $\kv=e^{v/4M}$, which turns $4M\ln\kv$ into $v$. Its distortion-function restrictions carry over unchanged: since $Y$ takes every value in $[Y_0,\infty)$ on $\mathcal D_+$, $f$ must be affine there (Lemma~\ref{lem:stealth}), and the distortion of Ref.~\cite{DeserWoodard2019} admits the screened configurations of Corollary~\ref{cor:screened}(a) on domains with bounded $H_+$. The fields are singular only on the past horizon $\kv=0$ (absent in a collapse spacetime, where the metric is Schwarzschild only outside the collapsing matter; this absence does not by itself make the solution admissible, since the auxiliary data produced by a collapse would follow only from the causal equations in the full geometry, including the matter region) and at $r=0$ ($\ln(1+w)\to-\infty$); at large $r$, $H_+=t+O(1/r)$, so the fields are bounded at fixed $t$ but grow polynomially in $t$ (linearly for $X$ and, if $b\neq0$, for $V$; quadratically for $Y$ and, if $b\neq0$, for $U$). The mirror family with $H_-$ is regular on $\mathcal D_-$.

\subsection{Closed-form nonzero source and sigma-model realization}
\label{sec:ksource}
By Lemma~\ref{lem:hess}, $X=Y=V=0$, $U=U_0+U_1H_+$ gives $T_{\mu\nu}=-c\nabla_\mu\nabla_\nu H_+$, $c=U_1/\kappa^2$. Using Eqs.~\eqref{eq:hesskruskal} and $\Dil H_+=16M^3/r^2$ one finds, in closed form,
\begin{align}
T_{\ku\ku}&=-\frac{c\,\Xi^2\kv^2}{32\,M\,r^2},\qquad T_{\ku\kv}=-\frac{2cM^2\Xi}{r^3},\nonumber\\
T_{\kv\kv}&=\frac{8cM^3\,(r^2+4Mr-4M^2)}{r^4\,\kv^2},\qquad T^\theta{}_\theta=\frac{4cM^2}{r^3},\label{eq:kT}
\end{align}
with $r=2M(1+w)$ and $\Xi$ from Eq.~\eqref{eq:lambert}. These satisfy $T^a{}_a=\frac4\Xi T_{\ku\kv}=-2T^\theta{}_\theta$ (tracelessness) and were checked symbolically against the Hessian. In particular, $\nabla_\theta\nabla_\theta H_+=4M^2/r$, in agreement with the EF calculation in Eq.~\eqref{eq:hessEF}. Direct evaluation of Eq.~\eqref{eq:kmetric} with $W=U_1H_+$ also reproduces the components of Eq.~\eqref{eq:kT} to the same precision as the numerical stealth check. All components are finite on $\mathcal D_+$, in particular on $\ku=0$ for $\kv>0$. Near the past horizon $T_{\kv\kv}\propto\kv^{-2}$ diverges even though scalar invariants such as $T^\mu{}_\nu T^\nu{}_\mu$ stay finite (Eq.~\eqref{eq:Tinv} of Sec.~\ref{sec:admiss}, a function of $r$ only) (the term $\nabla_\mu\nabla_\nu t$ is not a smooth tensor at the bifurcation sphere); so the source is regular on $\mathcal D_+$ only. Replacing $\ln\kv$ by $\ln|\kv|$ in Eq.~\eqref{eq:Hplus} gives a separate harmonic function on $\kv<0$, but no nonzero multiple of either branch extends smoothly across $\kv=0$.

Applying Prop.~\ref{prop:sigma} with $\Phi^1=\ku$, $\Phi^2=\kv$ (so $g_{12}=\Xi/2$, $g_{11}=g_{22}=0$) and $Q=h_0q_m^2$:
\begin{align}
\mathcal G_{11}&=-\frac{c\,\Xi^2(\Phi^2)^2}{32Mr^2},\nonumber\\ \mathcal G_{22}&=\frac{8cM^3}{r^4(\Phi^2)^2}\nonumber\\ &\quad\times(r^2+4Mr-4M^2),\nonumber\\
\mathcal G_{12}&=-\Xi\Bigl(\frac{4cM^2}{r^3}+\frac Q{2r^4}\Bigr),\nonumber\\ \mathcal V&=-\frac{4cM^2}{r^3}-\frac Q{2r^4},\label{eq:Gkr}
\end{align}
where $r=2M[1+W_0(-\Phi^1\Phi^2/e)]$ and $\Xi=\Xi(r)$. All couplings are explicit and analytic for $\Phi^2>0$, $\Phi^1\Phi^2<1$ (the field-space image of $\mathcal D_+$), with no pole at $\Phi^1=0$ (the future horizon). This is an exact solution of the localized DW equations with nonzero, variationally derived matter on $\mathcal D_+$. As in the EF case, $\mathcal G_{AB}$ is not asserted positive definite (sign-indefinite kinetic matrices are familiar from wormhole matter \cite{MorrisThorne1988}), the NEC is violated on the future horizon for every $c\neq0$ (Prop.~\ref{prop:nec}(b)), $r=0$ is not regularized, and compatibility with Prop.~\ref{prop:retarded} fails.

\subsection{Regularity across both horizons}
\label{sec:both}
The wave operator preserves boost weight. Since $\partial_t$ is Killing, $\LL$ commutes with $\mathcal B=\kv\partial_\kv-\ku\partial_\ku$. A function of weight $k\geq0$ has the form $\kv^k\Phi(s)$, $s=\ku\kv$ (weight $-k$: $\ku^k\Phi(s)$), and
\begin{equation}
\LL(\kv^k\Phi)=\kv^k\Bigl\{\frac4\Xi\bigl[s\Phi''+(k+1)\Phi'\bigr]-\frac{k\Phi+2s\Phi'}{2Mr}\Bigr\}.
\end{equation}
In the variable $\rho$ ($ds/d\rho=-\rho e^\rho$), $\LL F=0$ becomes
\begin{equation}
\rho(1-\rho)\Phi_{\rho\rho}+(1-2\rho-k\rho^2)\Phi_\rho-k\rho\,\Phi=0.\label{eq:modeODE}
\end{equation}
For $k=0$, $\Phi'=C/[\rho(1-\rho)]$, i.e.\ $\Phi=C\ln|1-1/\rho|+\text{const}$, singular at $\rho=1$ unless $C=0$: the static case of Theorem~\ref{thm:static}.

\begin{proposition}[regular modes]\label{prop:modes}
For each integer $k\geq0$ the exponent-$0$ solution $\Phi_k$ of Eq.~\eqref{eq:modeODE} at $\rho=1$ (indicial exponents $0,-k$), normalized by $\Phi_k|_{\rho=1}=\Phi_k|_{y=0}=\Phi_k|_{s=0}=c_0=1$ (the horizon value; it is \emph{not} a condition at $\rho=0$, the curvature singularity), is unique and real analytic, $\Phi_k=\sum_n c_n y^n$, $y=(r-2M)/2M$,
\begin{equation}
c_{n+1}=-\frac{(n^2+(2k+1)n+k)\,c_n+k\,n\,c_{n-1}}{(n+1)(n+k+1)},\quad c_0=1,\label{eq:recursion}
\end{equation}
with $c_{-1}=0$. By Fuchs' theorem the series converges at least for $|y|<1$ (the nearest other singular point of Eq.~\eqref{eq:modeODE} is $\rho=0$, i.e.\ $y=-1$). For $k\geq1$, $\Phi_k>1$ and $\Phi_k'<0$ on $0<\rho<1$, and, as $\rho\to0$,
\begin{equation}\label{eq:Bk}
\begin{aligned}\Phi_k&=A_k+B_k\ln\rho+O(\rho|\ln\rho|),\\ B_k&=-k\int_0^1e^{ks}s(1-s)^k\Phi_k(s)\,ds<0,\end{aligned}
\end{equation}
so $\Phi_k\to+\infty$ as $r\to0$ and the radius is exactly $1$. For $k\geq1$ and $\rho>1$, $G_k\equiv\rho\Phi_k$ increases from $G_k(1)=1$ to a finite limit $C_k>1$; hence $\Phi_k>1/\rho$ there, and $\Phi_k>0$ for all $\rho>0$. Since Eq.~\eqref{eq:modeODE} has no singular point on $0<\rho<\infty$ other than $\rho=1$, where $\Phi_k$ is analytic, the solution continues analytically along the real axis to all $r>0$. Therefore $F^+_k=\kv^k\Phi_k(\ku\kv)$ and $F^-_k=\ku^k\Phi_k(\ku\kv)$ are real-analytic harmonic functions on the whole chart, across \emph{both} horizons. E.g.\ $c_1=-\frac k{k+1}$, $c_2=\frac{k(2k+1)}{2(k+1)(k+2)}$ and $\Phi_1=1+\frac s{2e}+\frac{3s^2}{4e^2}+\dots$
\end{proposition}
\pf Frobenius at $y=0$: the exponents $0$ and $-k$ differ by an integer, but the exponent-$0$ solution exists because the denominator $(n+1)(n+k+1)$ in Eq.~\eqref{eq:recursion} never vanishes; $ds/d\rho\neq0$ for $\rho>0$ transfers analyticity to $(\ku,\kv)$. The recursion and $\LL F^+_1=0$ were verified with computer algebra. For $\rho\to0$, multiply Eq.~\eqref{eq:modeODE} by $e^{k\rho}(1-\rho)^k$: with $P_k=e^{k\rho}\rho(1-\rho)^{k+1}$ it becomes $(P_k\Phi_k')'=k\rho e^{k\rho}(1-\rho)^k\Phi_k$. Since $P_k(1)=0$ and $\Phi_k$ is analytic at $\rho=1$, $P_k(\rho)\Phi_k'(\rho)=-k\int_\rho^1e^{ks}s(1-s)^k\Phi_k(s)\,ds$. On any interval $(\rho_1,1]$ on which $\Phi_k>0$ the right side is negative and $P_k>0$, so $\Phi_k'<0$ and $\Phi_k\geq1$ there; a largest zero $\rho_1\in(0,1)$ would therefore have $\Phi_k(\rho_1)\geq1$, so $\Phi_k$ has no zero, and $\Phi_k>1$, $\Phi_k'<0$ on $(0,1)$. At $\rho=0$ the indicial exponents are $(0,0)$, so $\Phi_k=A_k+B_k\ln\rho+O(\rho|\ln\rho|)$ and $P_k\Phi_k'\to B_k$, because $P_k\sim\rho$; letting $\rho\to0$ gives Eq.~\eqref{eq:Bk}, the integral converging at $s=0$ because $s\Phi_k(s)=O(s|\ln s|)$, and $B_k<0$ because the integrand is positive. Since $\Phi_k$ is unbounded as $\rho\to0^+$, its series cannot converge beyond $|y|=1$. For $k=0$, $\Phi_0\equiv1$. For $k\geq1$ and $\rho>1$, $G_k=\rho\Phi_k$ satisfies $G_k''+a_kG_k'=bG_k$, with $a_k=(1+k\rho^2)/[\rho(\rho-1)]>k$ and $b=1/[\rho^2(\rho-1)]>0$, and $G_k(1)=1$, $G_k'(1)=1+c_1=1/(k+1)>0$. At a first zero $\rho_1>1$ of $G_k'$ one would have $G_k(\rho_1)>1$ and $G_k''(\rho_1)=bG_k>0$, which is impossible after $G_k'>0$; hence $G_k'>0$ and $G_k>1$ on $\rho>1$. With $A'=a_k$, integrating $(e^AG_k')'=e^AbG_k$ from $\rho_0>1$ and using $A(\rho)-A(s)\geq k(\rho-s)$ and $G_k(s)\leq G_k(\rho)$ gives $G_k'/G_k\leq G_k'(\rho_0)e^{-k(\rho-\rho_0)}+\int_{\rho_0}^\rho e^{-k(\rho-s)}b(s)\,ds$, whose integral over $\rho>\rho_0$ is at most $[G_k'(\rho_0)+\int_{\rho_0}^\infty b\,ds]/k<\infty$. Thus $G_k$ is bounded and, being increasing, tends to a limit $C_k>1$. \eop

\begin{corollary}[Bifurcation-sphere classification]\label{cor:class}
Let $F$ be a real-analytic spherical solution of $\Box F=0$ near $\ku=\kv=0$. Then
\begin{equation}
\begin{aligned}
F={}&g_0+\sum_{k\ge1}\bigl(g^+_kF^+_k+g^-_kF^-_k\bigr),\\
F(0,\kv)={}&g_0+\sum_{k\ge1}g_k^+\kv^k,\\
F(\ku,0)={}&g_0+\sum_{k\ge1}g_k^-\ku^k.
\end{aligned}
\end{equation}
The series converges in the polydisc of absolute convergence of the Taylor series of $F$. In particular, a static solution is constant. Conversely, for \emph{prescribed} horizon data the modal sum converges near the bifurcation sphere if the data are analytic (see below); otherwise it is only formal: its convergence is not established here, except trivially when finitely many $g_k^\pm$ are nonzero.
\end{corollary}
\pf Regroup the absolutely convergent double series $\sum a_{mn}\ku^m\kv^n$ by boost weight $w=n-m$. Each sector $\kv^w\sum_m a_{m,m+w}s^m$ is analytic. Since $\LL$ preserves weight, it solves $\LL F_w=0$ and thus equals $g_wF^\pm_{|w|}$ by Prop.~\ref{prop:modes}. The coefficient $g_w$ is the Taylor coefficient of the restriction on the corresponding horizon. \eop

\noindent\emph{Prescribed analytic data.} With $\Psi=rF$, $\Box F=0$ becomes $\Psi_{,\ku\kv}=(r_{,\ku\kv}/r)\Psi$. Data $a(\ku)=\Psi(\ku,0)$ and $b(\kv)=\Psi(0,\kv)$ with $a(0)=b(0)$ determine the solution through
\begin{equation}\label{eq:goursat}
\begin{aligned}
\Psi(\ku,\kv)={}&a(\ku)+b(\kv)-a(0)\\
&+\int_0^\ku\!\!\int_0^\kv\frac{r_{,\xi\zeta}}{r}\,\Psi(\xi,\zeta)\,d\zeta\,d\xi .
\end{aligned}
\end{equation}
The kernel $q=r_{,\ku\kv}/r$ is analytic for $|\ku\kv|<1$. For analytic $a$ and $b$, take a compact polydisc $|\ku|\leq\delta_1$, $|\kv|\leq\delta_2$, with $\delta_1\delta_2<1$ and $\delta_{1,2}$ smaller than the radii of convergence of $a$ and $b$, on which $|q|\leq\Lambda$ and $|\Psi_0|\leq K$, where $\Psi_0=a(\ku)+b(\kv)-a(0)$. By induction, the Picard iterates of Eq.~\eqref{eq:goursat}, integrated along straight segments, satisfy $|\Psi_{n+1}-\Psi_n|\leq K(\Lambda|\ku||\kv|)^{n+1}/[(n+1)!]^2$, so they converge uniformly there; the limit is analytic, and the Corollary gives the convergence of its modal sum in that polydisc. Nothing is claimed for nonanalytic data or away from the bifurcation sphere.\par

The individual analytic modes constructed in Proposition~\ref{prop:modes} and the local characteristic-data result above address different questions from the smooth Cauchy problem considered next. In particular, convergence of the prescribed analytic horizon expansion is local near the bifurcation sphere.

\begin{theorem}[Global harmonic functions]\label{thm:cauchy}
Let $\mathcal M_K$ be the maximally extended Kruskal manifold, with $r=0$ removed, defined by $\ku\kv<1$ and the spherical factor $S^2$. It is globally hyperbolic and $\Sigma_0=\{T=0\}$ is a Cauchy hypersurface of $\mathcal M_K$ \cite{HawkingEllis}. By well-posedness of the wave equation on globally hyperbolic manifolds \cite{BarGinouxPfaffle2007}, smooth spherically symmetric data $(H,\partial_TH)|_{\Sigma_0}$ give a unique smooth spherically symmetric solution on $\mathcal M_K$, in particular across both horizons and the bifurcation sphere; compactly supported data give $H$ vanishing outside the causal future and past of the support. ``Global'' means on all of $\mathcal M_K$ (that is, for $r>0$): nothing is asserted about geodesic completeness, about the singular boundary $r=0$ (where the modes $F_k^\pm$, $k\geq1$, diverge, Prop.~\ref{prop:modes}), or about energy control of the data.
\end{theorem}

\begin{theorem}[Horizon-crossing stealth]\label{thm:kstealth}
For any harmonic $H$ from Prop.~\ref{prop:modes} or Thm.~\ref{thm:cauchy}, Eq.~\eqref{eq:stealth} yields smooth $X,Y,V,U$ with $T_{\mu\nu}=0$ on the entire chart, for $f$ affine, with slope $2b/x$, on the range of $Y$. Lemma~\ref{lem:hess} also yields a smooth conserved source, $T_{\mu\nu}=-(U_1/\kappa^2)\nabla_\mu\nabla_\nu H$, nonzero precisely where $U_1\nabla_\mu\nabla_\nu H\neq0$, with angular component
\begin{equation}
\kappa^2T^\theta{}_\theta=\frac{U_1\Dil H}{4Mr}.
\end{equation}
For $H=F_1^+$ at $\ku=0$, this equals $U_1\kv/(8M^2)$.
\end{theorem}

The profiles of $F_k^\pm$ can be expressed in terms of confluent Heun functions. The confluent-Heun reduction is familiar from the separated Schwarzschild wave equation, including its ingoing EF form~\cite{PhilippPerlick2015}. Here integer boost weights impose analyticity at the bifurcation sphere and select the normalized radial profile used in the two-horizon constructions. Eq.~\eqref{eq:modeODE} has regular singular points at $\rho=0,1$ and, for $k\geq1$, an irregular one of rank one at $\infty$, i.e.\ it is of confluent Heun type. Explicitly, with $z=1-\rho$ and $\mathcal F_k(z)=\Phi_k(1-z)$ it becomes

\begin{equation}\label{eq:heunk}
\mathcal F_k''+\Bigl(-k+\frac{k+1}z+\frac1{z-1}\Bigr)\mathcal F_k'-\frac kz\,\mathcal F_k=0,
\end{equation}
the confluent Heun equation in the standard Maple five-parameter convention,
\begin{equation}\label{eq:heundef}
\begin{aligned}
y''+\left(\alpha+\frac{\beta+1}{z}
+\frac{\gamma+1}{z-1}\right)y'\\
+\left(\frac{\mu}{z}+\frac{\nu}{z-1}\right)y&=0,
\end{aligned}
\end{equation}
with $\mu=\tfrac12(\alpha-\beta-\gamma+\alpha\beta-\beta\gamma)-\eta$ and $\nu=\tfrac12(\alpha+\beta+\gamma+\alpha\gamma+\beta\gamma)+\delta+\eta$; the choice $(\alpha,\beta,\gamma,\delta,\eta)=(-k,k,0,\tfrac{k^2}2,-\tfrac{k^2}2)$ gives $\mu=-k$ and $\nu=0$. Since $\Phi_k$ is the exponent-$0$ solution at $z=0$ with $\mathcal F_k(0)=1$,
\begin{equation}\label{eq:heunmodes}
\begin{aligned}
\Phi_k(\rho)&=\operatorname{HeunC}\bigl(-k,k,0,\tfrac{k^2}2,-\tfrac{k^2}2,1-\rho\bigr),\\
F_k^+&=\kv^k\,\Phi_k(\rho),\quad F_k^-=\ku^k\,\Phi_k(\rho),\\
\rho&=1+W_0(-\ku\kv/e),
\end{aligned}
\end{equation}
where $\operatorname{HeunC}$ is continued analytically along $0<\rho<\infty$ from its series at $z=0$, which for $k\geq1$ converges only for $|z|<1$ (Prop.~\ref{prop:modes}).\par
\begin{figure*}[t]
\centering
\includegraphics[width=\textwidth,height=0.70\textheight,keepaspectratio]{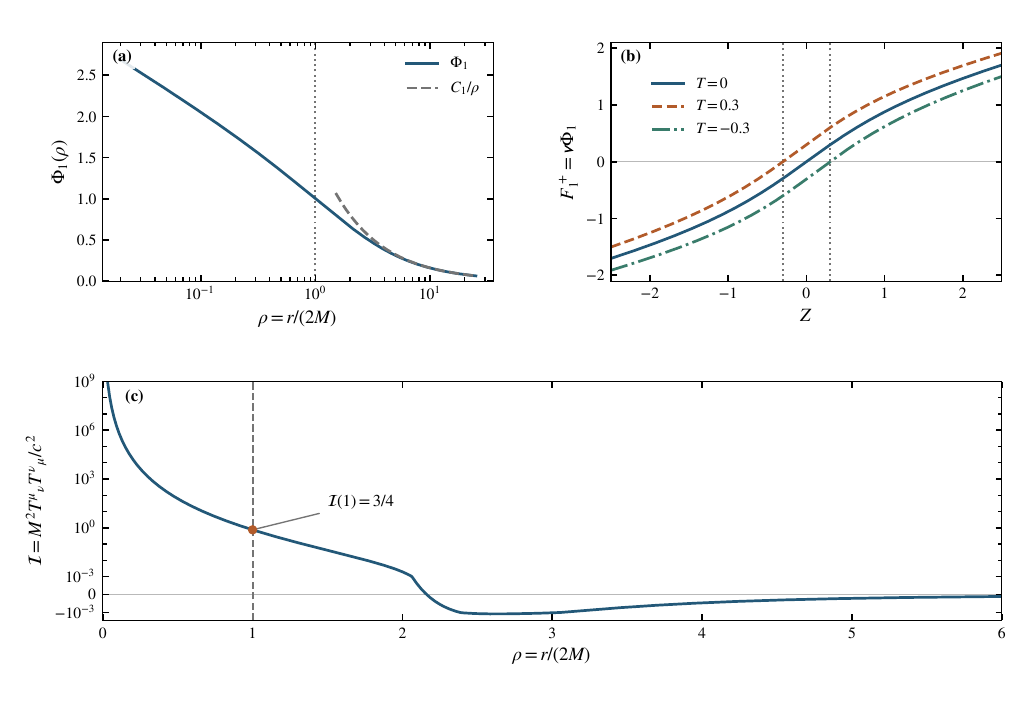}
\caption{Regular Kruskal mode $F_1^+=\kv\,\Phi_1(\ku\kv)$ in panels (a)--(b), and, separately, the quadratic invariant of the Hessian source associated with $H_+$ in panel (c), for $M=1$ and $c=1$. (a) Radial profile $\Phi_1(\rho)$, normalized by $\Phi_1(1)=1$, showing logarithmic growth toward $r=0$ and an asymptotic tail proportional to $1/\rho$. (b) $F_1^+$ along the $Z$ direction at fixed $T=0,\pm0.3$; the profiles extend smoothly across both horizons, marked by dotted lines at $Z=\pm0.3$ for $T=\pm0.3$. (c) Dimensionless quadratic invariant $M^2 T^\mu{}_{\nu}T^\nu{}_{\mu}/c^2$, finite at the horizon $r=2M$ (dashed line).}
\label{fig:F1}
\end{figure*}

A search for solutions of the form $e^{a\rho}\rho^m$ times a polynomial for $k=1,2,3$ yielded no such representation. We therefore evaluate the horizon-normalized solution by the recurrence~\eqref{eq:recursion} and its numerical continuation in Sec.~\ref{sec:modechecks}. The logarithmic divergence at $r=0$ follows from Proposition~\ref{prop:modes} and is illustrated in Fig.~\ref{fig:F1}(a). The absence of spatial decay for these modes follows directly from the radial estimate. By Prop.~\ref{prop:modes}, $\rho\Phi_k\to C_k\in(1,\infty)$, so in region I $F_k^+\sim C_k\rho^{k/2-1}e^{k(t+r)/4M}$ and $F_k^-\sim(-1)^kC_k\rho^{k/2-1}e^{k(r-t)/4M}$ grow exponentially in $r$. The modes $F_k^-$ are the time reverses of $F_k^+$ up to the overall factor $(-1)^k$: $T\mapsto-T$ at fixed $Z$ maps $(\ku,\kv)\mapsto(-\kv,-\ku)$, so $F_k^+(-T,Z)=(-1)^kF_k^-(T,Z)$. Localized solutions are obtained from compactly supported data of Thm.~\ref{thm:cauchy}.

\subsection{Numerical checks of the horizon-regular modes}
\label{sec:modechecks}

We set $M=1$ for the numerical checks and start the radial continuation from the horizon series in Eq.~\eqref{eq:recursion}. For $k=1$, the ratios $c_{n+1}/c_n$ are $-0.9901$, $-0.9950$, and $-0.9975$ for $n=100$, $200$, and $399$, consistent with the unit radius of convergence established in Proposition~\ref{prop:modes}. The sequence $(-1)^{n+1}nc_n$ gives $-0.3787590$ at $n=400$ and $-0.3787579$ at $n=4000$, approaching the coefficient $B_1$ of the logarithmic term in Eq.~\eqref{eq:Bk}. At $y=0.6$ and $0.9$, direct evaluation of the horizon series agrees to $20$ digits with Taylor continuation from $y=0.3$, giving $0.767504185\ldots$ and $0.685737753\ldots$, respectively.

We also evaluate $\LL F_1^+$ using Taylor-series derivatives in Kruskal coordinates. At points $(-0.2,0.3)$, $(-0.05,2)$, $(-3,1.5)$, and $(-0.001,0.8)$ in region I, $(0.4,0.5)$ and $(0.1,0.6)$ in region II, and $(0,1)$ on the future horizon, the absolute residual is at most $5\times10^{-40}$ in $40$-digit arithmetic. These points lie within $|y|<1$, with maximum $|y|\simeq0.77$.

On the interior side, $\Phi_1=1.579,\,2.052,\,2.331,\,2.688$ at $\rho=0.3,\,0.1,\,0.05,\,0.02$, respectively. The successive secant slopes with respect to $\ln\rho$ are $-0.43$, $-0.40$, and $-0.39$ and approach $B_1$. At $\rho=0.2,\,0.1,\,0.05,\,0.02$, the values for $k=2$ are $2.158,\,2.647,\,3.120,\,3.730$, and those for $k=3$ are $2.428,\,3.072,\,3.703,\,4.519$. For precise estimates of $B_k$ we continue the horizon series to $\rho=1/4$ in $60$-digit arithmetic and match $(\Phi_k,\Phi_k')$ to the Frobenius basis $\{\phi_1,\phi_1\ln\rho+\psi\}$ with $\phi_1(0)=1$ and $\psi(0)=0$. Direct continuation to $\rho=10^{-25}$ gives $\rho\Phi'_k$ within order $10^{-25}$ of the unrounded matched values, consistent with $\rho\Phi'_k=B_k(1+\rho)+O(\rho^2\ln\rho)$. Double-precision quadrature of Eq.~\eqref{eq:Bk} agrees to better than $10^{-14}$.

On the exterior side, continuation gives $\Phi_1=0.4869,\,0.2622,\,0.1452$ at $\rho=3,\,6,\,11$, respectively, so $\rho\Phi_1$ approaches the limiting coefficient $C_1$. To estimate $C_k$ we use $\Phi_k\sim C_k\sum_{m\ge0}a_m\rho^{-m-1}$ and truncate at $m=8$, with $a_0=1$, $a_1=0$, and the remaining coefficients determined by
\begin{equation}
kma_m=m(m-1)a_{m-1}-(m-1)^2a_{m-2}\quad(m\ge2).
\end{equation}

Exterior Taylor steps are capped at $\Delta\rho=0.75$ to retain precision in the presence of the exponentially decaying solution proportional to $\rho^{-k-1}e^{-k\rho}$. The estimates of $C_k$ for $k=1,2,3$ agree to better than $10^{-12}$ between $\rho=80$ and $\rho=160$. Table~\ref{tab:modecoeffs} collects the interior logarithmic and exterior asymptotic coefficients.

\begin{table}[t]
\centering
\caption{Logarithmic coefficients $B_k$ at $\rho=0$ and exterior coefficients $C_k=\lim_{\rho\to\infty}\rho\Phi_k(\rho)$ for the horizon-normalized modes.}
\label{tab:modecoeffs}
\begin{tabular}{crr}
\toprule
$k$ & $B_k$ & $C_k$ \\
\midrule
1 & $-0.378757848$ & $1.6056924882$ \\
2 & $-0.646957848$ & $1.2790555422$ \\
3 & $-0.867478979$ & $1.1799512536$ \\
4 & $-1.0596$      & $1.1326$ \\
5 & $-1.2321$      & $1.1049$ \\
6 & $-1.3902$      & $1.0867$ \\
\bottomrule
\end{tabular}
\end{table}

\subsection{Nonvacuum solution regular across both horizons and satisfying the standard matter energy conditions}
\label{sec:kcanonical}
The preceding Hessian sources need not satisfy the null energy condition. We now give a different, exact \emph{nonvacuum} solution of the complete localized variational equations, regular on the entire maximally extended Kruskal manifold away from $r=0$, whose material stress tensor obeys the null, weak, dominant, and strong energy conditions. The construction uses an affine distortion $f(Y)$ and requires neither a magnetic field nor nonlinear electrodynamics: one minimally coupled, canonical, massless scalar suffices. The affine distortion, with slope $2b/a>0$, is needed only for the particular family of Theorem~\ref{thm:canonical}: the same stress tensor follows from Corollary~\ref{cor:screened}(b), with $X=0$ and $U=U_0$, for $f\equiv0$ and, on domains where $Y<0$, in the screened sector of the revised model (Sec.~\ref{sec:model}), and, with $U=U_0-a\alpha H$, for any affine $f=\alpha Y+\beta$. It is therefore a property of the localized auxiliary system rather than of the distortion function.

\begin{theorem}[Global canonical-scalar source]\label{thm:canonical}
Let $H$ be any real, smooth, nonconstant, spherically symmetric solution of $\Box H=0$ on $\mathcal M_K=\{\ku\kv<1\}\times S^2$, and let $a\ne0$ and $b$ be constants with $ab>0$. Define
\begin{equation}\label{eq:canonicalfields}
\begin{aligned}
X&=aH,\quad V=bH,\\
Y&=Y_0+\tfrac12a^2H^2-aH,\\
U&=U_0-abH^2+2bH,\\
f(Y)&=f_0+\tfrac{2b}{a}(Y-Y_0),\\
\varphi&=\tfrac{\sqrt{ab}}{\kappa}H.
\end{aligned}
\end{equation}
Take the physical matter action
\begin{equation}\label{eq:canonicalaction}
S_{\rm m}=\frac12\int d^4x\sqrt{-g}\,\nabla_\mu\varphi\nabla^\mu\varphi.
\end{equation}
Then all four auxiliary equations, all ten metric equations, and the scalar Euler--Lagrange equation are satisfied exactly on Schwarzschild, with
\begin{equation}\label{eq:canonicalWK}
W=1+U_0+f_0,\qquad K_{\mu\nu}=ab\,H_\mu H_\nu,
\end{equation}
\begin{equation}\label{eq:canonicalT}
T_{\mu\nu}=\frac{ab}{\kappa^2}\left[H_\mu H_\nu-\frac12g_{\mu\nu}(\nabla H)^2\right].
\end{equation}
The matter tensor is nonzero wherever $\nabla H\ne0$, is smooth on the domain where $H$ is smooth (in particular, throughout $\mathcal M_K$ under the stated hypothesis), and satisfies NEC, WEC, DEC, and SEC at every point of that domain. The separate $H_+$ solution is defined only on $\mathcal D_+$ and is not globally regular in Kruskal. This configuration solves the \emph{localized} theory; it is excluded by the strict retarded zero-data prescription.
\end{theorem}
\pf Because $\Box H=0$ and $R=0$, $\Box X=\Box V=0$. The product identity $\Box H^2=2(\nabla H)^2$ gives
\begin{equation}
\Box Y=a^2(\nabla H)^2=(\nabla X)^2,
\end{equation}
and
\begin{equation}
\Box U=-2ab(\nabla H)^2=-2\nabla_\mu(V\nabla^\mu X).
\end{equation}
The distortion function is affine and its slope is $f_Y=2b/a$, consistent with $\Box V=Rf_Y=0$. Direct substitution gives
\begin{equation}
W=1+U_0+f_0-abH^2+2bH+abH^2-2bH,
\end{equation}
so $W$ is constant. The three contributions to $K_{\mu\nu}$ have coefficients $(-2a^2bH+2ab)$, $a^2bH$, and $(a^2bH-ab)$, respectively, multiplying $H_\mu H_\nu$; their sum is $ab$. Since $G_{\mu\nu}=0$, Eq.~\eqref{eq:grav} reduces to $K_{\mu\nu}-g_{\mu\nu}K/2=\kappa^2T_{\mu\nu}$, exactly the stress tensor obtained by varying Eq.~\eqref{eq:canonicalaction} with $\varphi=\sqrt{ab}\,H/\kappa$. Its Euler--Lagrange equation is $\Box\varphi=0$, already satisfied. This proves the full localized variational system, not merely an algebraic stress-tensor reconstruction.\eop

For constant $W$, the auxiliary stress balance on Ricci-flat Schwarzschild follows directly from the metric equation. Moving the auxiliary contribution to the right-hand side of the metric equation defines $T^{\rm(aux,eff)}_{\mu\nu}=-(K_{\mu\nu}-g_{\mu\nu}K/2)/\kappa^2=-T_{\mu\nu}$. Hence $T^{\rm(aux,eff)}_{\mu\nu}k^\mu k^\nu=-(k^\mu\nabla_\mu\varphi)^2\leq0$; the effective auxiliary NEC is strictly violated whenever the contraction is nonzero, and otherwise saturated. This bookkeeping does not, by itself, prove a propagating ghost or perturbative instability. The canonical family is related to Lemma~\ref{lem:stealth} by the linear shifts $Y\mapsto Y-aH$ and $U\mapsto U+2bH$. The same $T_{\mu\nu}$ follows from the configuration of Corollary~\ref{cor:screened}(b), $X=0$, $Y=Y_0+aH$, $V=bH$, $U=U_0$, and, for an affine $f$ of slope $\alpha$, from the same configuration with $U=U_0-a\alpha H$ (remark after Corollary~\ref{cor:screened}); with $X=0$, only the pair $(V,Y)$ contributes to $K_{\mu\nu}$. The algebraic auxiliary ansatz also exists for $ab<0$, but a real scalar realizing the required source then has a negative kinetic sign, not a canonical positive-energy action.

To construct an explicit Kruskal example, write $\ku=T-Z$, $\kv=T+Z$. The scalar $H$ solves the regular equation
\begin{equation}\label{eq:canonicalwave}
\frac4\Xi H_{,\ku\kv}-\frac{\ku H_{,\ku}+\kv H_{,\kv}}{2Mr}=0,
\end{equation}
where $r=2M[1+W_0(-\ku\kv/e)]$. For $k=1$, Eq.~\eqref{eq:heunmodes} gives the horizon-analytic solution of $\rho(1-\rho)\Phi_1''+(1-2\rho-\rho^2)\Phi_1'-\rho\Phi_1=0$ with $\Phi_1(1)=1$, $\Phi_1(\rho)=\operatorname{HeunC}(-1,1,0,\tfrac12,-\tfrac12,1-\rho)$. Thus a fully specified analytic Kruskal mode is
\begin{equation}\label{eq:canonicalmode}
\begin{aligned}
H(T,Z)={}&H_*+A_0(T+Z)\\
&\times\operatorname{HeunC}\!\left(
-1,1,0,\tfrac12,-\tfrac12,\right.\\
&\left.\hspace{2.4em}-W_0\!\left(\frac{Z^2-T^2}{e}\right)\right),
\quad A_0\ne0.
\end{aligned}
\end{equation}
Here $W_0$ is the principal real Lambert branch; the formula is understood by analytic continuation of the horizon-normalized Heun solution along $0<\rho<\infty$ (not by a single Taylor series for all $r$). Near $\rho=1$,
\begin{equation}\label{eq:heunseries}
\Phi_1(\rho)=1-\tfrac12(\rho-1)+\tfrac14(\rho-1)^2
-\tfrac7{48}(\rho-1)^3+O((\rho-1)^4).
\end{equation}
The mode is analytic at both $\ku=0$ and $\kv=0$, including their intersection, and is nonconstant. Accordingly, $Y=Y_0+a^2H^2/2-aH$ and $f(Y)=f_0+(2b/a)(Y-Y_0)$ are generically nonconstant while $W=1+U_0+f_0$ remains constant. The mode does not decay in the asymptotic region and is not a finite-energy, spatially localized excitation. For physically localized smooth initial disturbances, one should instead choose nonconstant smooth compactly supported Cauchy data for $H$ on $T=0$; the resulting globally smooth solution exists uniquely but is not, in general, a single closed-form Heun mode. Both constructions require nonzero auxiliary homogeneous data and are excluded by the strict causal zero-data prescription.
In Kruskal null coordinates, writing $h_\ku=\partial_\ku H$, $h_\kv=\partial_\kv H$, the independent covariant components are
\begin{align}\label{eq:canonicalcomponents}
T_{\ku\ku}&=\frac{ab}{\kappa^2}h_\ku^2,&
T_{\kv\kv}&=\frac{ab}{\kappa^2}h_\kv^2,\nonumber\\
T_{\ku\kv}&=0,&
T_{\theta\theta}&=\frac{2ab\,r^2}{\kappa^2\Xi}h_\ku h_\kv,\nonumber\\
T_{\phi\phi}&=\sin^2\theta\,T_{\theta\theta}.&&
\end{align}
All are smooth at $\ku=0$, $\kv=0$, and $\ku=\kv=0$; the factors $\Xi$ and $r$ are finite and nonzero there. At the bifurcation sphere, for the mode $H=A_0F_1^+$, $H_{,\ku}=0$, $H_{,\kv}=A_0$, so $T_{\kv\kv}=abA_0^2/\kappa^2>0$; thus the matter source is manifestly nonzero even at the bifurcation sphere. The source need not be nonzero everywhere: vanishing gradients at isolated points or regions are allowed.

For any null vector $k^\mu$, the material stress tensor gives
\begin{equation}\label{eq:canonicalNEC}
T_{\mu\nu}k^\mu k^\nu=(k^\mu\partial_\mu\varphi)^2\ge0.
\end{equation}
For a unit timelike observer $u^\mu$, let $a_0=u^\mu\varphi_\mu$ and let $s^2\ge0$ be the squared spatial norm of the gradient in the observer's orthonormal frame. Then
\begin{equation}
\rho_u=\frac12(a_0^2+s^2)\ge0,
\qquad |\boldsymbol j_u|=|a_0|s\le\rho_u.
\end{equation}
The first inequality proves WEC; the second proves DEC, since the energy-current four-vector is future-directed causal. Moreover $T=-(\nabla\varphi)^2$ and
\begin{equation}\label{eq:canonicalSEC}
(T_{\mu\nu}-\tfrac12Tg_{\mu\nu})u^\mu u^\nu
=(u^\mu\varphi_\mu)^2\ge0,
\end{equation}
proving SEC. These arguments are covariant and apply without change inside the horizons. The stress tensor is smooth for all $r>0$, although the Schwarzschild curvature singularity at $r=0$ remains.

The physical significance of the construction is that ordinary canonical matter can be accommodated without deforming the Schwarzschild metric: the compensating stress resides in the localized gravitational auxiliary sector, rather than in an exotic physical matter action. The $f\equiv0$ realization discussed after Corollary~\ref{cor:screened} identifies the homogeneous auxiliary modes as the essential ingredient. Positive material energy alone does not determine the kinetic signature or perturbative stability of these gravitational modes. The global existence statement is thus subject to the independent data restriction of Proposition~\ref{prop:retarded}, whose application to the Kruskal configurations is discussed next.

\subsection{Relation to the causal prescription}
\label{sec:kdata}
On any (partial) Cauchy hypersurface $\Sigma\subset\mathcal D_+$ the closed-form fields of Thm.~\ref{thm:kstealthclosed} are, by uniqueness of the Cauchy problem inside its domain of dependence, the retarded solutions with data $X|_\Sigma=xH_+$, $\partial_nX|_\Sigma=x\partial_nH_+$, and likewise for $Y,V,U$. They therefore solve the data-extended prescription of Sec.~\ref{sec:prescription} with nonzero, correlated data, and are excluded by the strict zero-data prescription (Prop.~\ref{prop:retarded}). They are solutions of the \emph{localized} system supported by nontrivial homogeneous auxiliary data, and we do not present them as physical solutions of the original nonlocal theory: their data encode information not generated by $R=0$ in the domain, and a compatible data prescription would have to be specified. The same restriction applies to the canonical-scalar fields of Thm.~\ref{thm:canonical}: nonzero homogeneous Cauchy data for $X$ and $V$ are required, and the resulting $Y$ and $U$ are fixed by sourced auxiliary equations with correspondingly nonzero data. Thus this family is also excluded by Prop.~\ref{prop:retarded}. In the realization of Corollary~\ref{cor:screened}(b), where $X=0$, the homogeneous modes are carried by $Y$ and $V$, both harmonic there, and they alone produce the canonical source.

\section{Physical admissibility, regularity taxonomy and comparison}
\label{sec:admiss}
\subsection{Kinds of regularity}
Finite components in one chart on a region do not guarantee regularity of the whole extension, nor stability. We therefore separate: (R1) regularity at the future horizon $\ku=0$, $\kv>0$; (R2) at the bifurcation sphere; (R3) at the past horizon $\kv=0$; (R4) temporal growth and asymptotics; (R5) the curvature singularity $r=0$. The $H_+$-based solutions satisfy only (R1), while the analytic modes $F_k^\pm$ have (R1)--(R3). The displayed $H_+$ and $F_k^\pm$ modes do not meet a decay requirement at all asymptotic ends; this does not exclude the canonical-scalar family with smooth, compactly supported Cauchy data (Thm.~\ref{thm:canonical}), which has finite propagation speed: $H$, the scalar $\varphi\propto H$ and $T_{\mu\nu}$ vanish outside $J^+(K)\cup J^-(K)$, the causal future and past of the initial support $K$~\cite{BarGinouxPfaffle2007}, where the auxiliary fields reduce to the constants $X=V=0$, $Y=Y_0$, $U=U_0$. Property (R5) fails for every mode $F_k^\pm$ with $k\geq1$, which diverges logarithmically at $r=0$ (Prop.~\ref{prop:modes}).

\subsection{Kinetic signature of the sigma-model realization}
\begin{proposition}[kinetic signature]\label{prop:kinetic}
Let $\mathcal G_{AB}$ be the field-space metric of Prop.~\ref{prop:sigma} for the Hessian source $T_{\mu\nu}=-c\nabla_\mu\nabla_\nu H$, with $H=H_+$ in (i)--(ii) and $H=F_1^+$ in (iii), $c=U_1/\kappa^2\neq0$, $Q=h_0q_m^2\ge0$.
(i) In the EF realization, at $r=2M$: $\mathcal G_{11}=c/4M$, $\mathcal G_{22}=-c/2M$ and
\[
\det\mathcal G=-\frac{32M^6c^2+(16M^3c+Q)^2}{256\,M^8}<0 .
\]
(ii) In the Kruskal closed-form realization of Eq.~\eqref{eq:Gkr},
\[
\begin{aligned}
\det\mathcal G={}&-\frac{\Xi^2}{4r^8}\Bigl[Q^2+16M^2crQ\\
&+c^2M^2r^2(r^2+4Mr+60M^2)\Bigr].
\end{aligned}
\]
The bracket is positive for every real $Q$ when $r>2(\sqrt2-1)M$, so $\mathcal G_{AB}$ is never positive definite there, in particular on the future horizon; for $c>0$, $Q\ge0$ it holds for all $r>0$. Moreover $\mathcal G_{\ku\ku}=T_{\ku\ku}<0$ for $c>0$.
(iii) For $H=F_1^+$ on $\ku=0$: $\mathcal G_{\kv\kv}=0$, so $\det\mathcal G=-\mathcal G_{\ku\kv}^2\le0$, with $\mathcal G_{\ku\kv}=-2c\kv/e-Q/(2eM^2)$. $\mathcal G_{AB}$ is indefinite where $\mathcal G_{\ku\kv}\neq0$ and degenerate at $\kv=-Q/(4cM^2)$, which lies on the future horizon for $c<0<Q$; there $\mathcal G_{\ku\ku}=-c\kv^3/2e^2>0$ and $\mathcal G_{AB}$ is positive semidefinite. For $Q=0$ the degeneracy point is the bifurcation sphere, where $\mathcal G_{AB}$ vanishes identically. In all cases $\mathcal G_{AB}$ is not positive definite at the points analyzed.
\end{proposition}
\pf Insert Eqs.~\eqref{eq:GEF}, \eqref{eq:Gkr} (checked symbolically); the bracket in (ii) is quadratic in $Q$ with discriminant $4c^2M^2r^2(4M^2-4Mr-r^2)<0$ iff $r^2+4Mr-4M^2>0$. For (iii), $\Phi_1'(0)=1/2e$, $\Phi_1''(0)=3/2e^2$, $(\ln\Xi)_{,\ku}=2\kv/e$ on $\ku=0$ give $T_{\ku\ku}=-c\kv^3/2e^2$, $T_{\kv\kv}=0$, $T_{\ku\kv}=-c\kv/e$, $T^\theta{}_\theta=c\kv/8M^2$. \eop

\noindent This concerns the realization with $\Phi^A$ equal to the coordinates; other matter models for the same $T_{\mu\nu}$ are not excluded by Prop.~\ref{prop:kinetic} alone, but the next result is model independent.

\subsection{Energy conditions}
\begin{proposition}[null energy condition]\label{prop:nec}
(a) \emph{Static reconstruction} (exterior, $\rho_{\rm m}=T^t{}_t$, $p_r=-T^r{}_r$, $p_t=-T^\theta{}_\theta$, $c=U_1/\kappa^2$):
\[
\rho_{\rm m}+p_r=\frac{2c(r-M)}{r^3(r-2M)},\qquad\rho_{\rm m}+p_t=\frac{c(3M-r)}{r^3(r-2M)} .
\]
The NEC is violated for $r>3M$ if $c>0$, and for every $r>2M$ if $c<0$.
(b) \emph{Hessian source of $H_+$}: $T(\partial_r,\partial_r)=-2cM/r^2$ with $\partial_r$ null in the EF chart, and $T(\partial_v,\partial_v)=c/4M$ on $r=2M$ ($\partial_v$ null there). Hence for every $c\neq0$ the NEC, and thus the WEC and DEC, is violated on the future horizon, for any matter model realizing this $T_{\mu\nu}$. In Kruskal form, $T_{\ku\ku}<0$ on $\mathcal D_+$ for $c>0$ and $T_{\kv\kv}<0$ for $c<0$, $r>2(\sqrt2-1)M$.
(c) For any harmonic $H$ and affinely parametrized null geodesic $\gamma$, $T(\dot\gamma,\dot\gamma)=-c\,(H\circ\gamma)''$.
(d) \emph{Hessian source of $F_1^+$ on the future horizon} ($\ku=0$, $\kv>0$): $T_{\ku\ku}=-c\kv^3/2e^2$, $T_{\kv\kv}=0$, $T_{\ku\kv}=-c\kv/e$, $T^\theta{}_\theta=c\kv/8M^2$. Every null vector at such a point is $k=\alpha\partial_\ku+\beta\partial_\kv+k^\theta\partial_\theta+k^\phi\partial_\phi$ with $\alpha\beta\ge0$, and
\[
T(k,k)=-\frac{c\,\kv^3}{2e^2}\,\alpha^2-\frac{4c\,\kv}{e}\,\alpha\beta .
\]
Hence the NEC is violated on the future horizon if $c>0$, and holds at these horizon points if $c<0$; for $c<0$ it fails nearby, by (e).
(e) \emph{Hessian source of $F_1^+$ near $\ku=0$:} the expression for $T_{\ku\ku}$ in (d) also holds on the segment $\ku=0$, $\kv<0$, where it is negative for $c<0$; and at fixed $\kv>0$, $T_{\kv\kv}=c\ku/e+O(\ku^2)$, negative for $c<0$ and small $\ku>0$, inside the black hole. Hence for no $c\neq0$ does this source satisfy the NEC on a neighborhood of a point of the future horizon.
\end{proposition}
\pf (a) from Eqs.~\eqref{eq:Dt}: $T^t{}_t-T^r{}_r=2c(r-M)/(r^4A)$, $T^t{}_t-T^\theta{}_\theta=c(3M-r)/(r^4A)$. (b) from Eq.~\eqref{eq:hessEF} and Eq.~\eqref{eq:kT}. (c) $\dot\gamma^\mu\dot\gamma^\nu\nabla_\mu\nabla_\nu H=(H\circ\gamma)''$. (d) Values from the proof of Prop.~\ref{prop:kinetic}(iii); for $k$ null, $\Xi\alpha\beta=r^2\gamma^2$ with $\gamma^2$ the squared angular norm, so $T(k,k)=T_{\ku\ku}\alpha^2+(2T_{\ku\kv}-\Xi T^\theta{}_\theta)\alpha\beta+T_{\kv\kv}\beta^2$, with $\Xi(2M)=16M^2/e$. (e) With $s=\ku\kv$, $H_{,\kv}=\Phi_1+s\Phi_1'$ and $H_{,\kv\kv}=\ku(2\Phi_1'+s\Phi_1'')$, while $(\ln\Xi)_{,\kv}=2\ku/e+O(\ku^2)$ at fixed $\kv$, so $\nabla_\kv\nabla_\kv H=-\ku/e+O(\ku^2)$; the values in (d) hold for either sign of $\kv$. \eop

For $c=\pm1$ and $\kv=0.7,1.5$, direct numerical evaluation on the horizon reproduces the components in Proposition~\ref{prop:nec}(d) to six digits. At fixed $\kv$ the numerical values for small positive $\ku$ confirm the leading term $c\ku/e$ in $T_{\kv\kv}$ in part~(e).

\noindent Thus the $H_+$ source requires exotic matter, as in wormhole physics \cite{MorrisThorne1988}; for $F_1^+$ the NEC fails on the future horizon for $c>0$ and immediately inside it for $c<0$. No NEC violation is claimed for arbitrary regular sources. For the stealth families $T_{\mu\nu}=0$ and all energy conditions hold trivially. By contrast, Theorem~\ref{thm:canonical} provides a nonzero canonical-scalar source satisfying all four standard energy conditions globally on $r>0$; the same source exists for $f\equiv0$ and for any affine $f$ (Corollary~\ref{cor:screened}(b)).

\subsection{\texorpdfstring{Sign of the effective coupling $W$}{Sign of the effective coupling W}}
\label{sec:Wsign}
In Eq.~\eqref{eq:action} $W$ multiplies $R$, so the effective squared Planck mass is $M_{\rm Pl,eff}^2=W/\kappa^2$, and $\kappa^2/W$ is the coefficient of $T_{\mu\nu}$ when Eq.~\eqref{eq:grav} is solved for $G_{\mu\nu}$; it need not coincide with the gravitational coupling measured in a given configuration, which also depends on the auxiliary dynamics. Where $W=0$ the Einstein term drops out of Eq.~\eqref{eq:grav}, and where $W<0$ the kinetic term of tensor perturbations, proportional to $W$, has the wrong sign. Positivity of $W$ is therefore an admissibility test independent of the energy conditions; it preserves the conventional sign of the tensor kinetic term but does not by itself guarantee stability of the complete system.

The stealth families (Lemma~\ref{lem:stealth}, Theorems~\ref{thm:kstealthclosed} and~\ref{thm:kstealth}) and the canonical source (Corollary~\ref{cor:screened}(b), Theorem~\ref{thm:canonical}) have constant $W=1+U_0+f(Y_0)$, that is, $1+U_0+f_0$ in Theorem~\ref{thm:canonical}, $1+U_0$ for $f\equiv0$ and in the screened sector, and $1+U_0+\alpha Y_0+\beta$ for $f=\alpha Y+\beta$; $U_0$ can be chosen so that $W>0$ on the whole domain, which does not imply absence of ghosts in the auxiliary sector. For the Hessian sources (Lemma~\ref{lem:hess}), $W=w_0+U_1H$, and we take $w_0>0$. In the static reconstruction of Sec.~\ref{sec:matter}, $H=\chi$ and $W$ vanishes at
\begin{equation}
r_W^\pm=\frac{2M}{1\mp e^{-2Mw_0/U_1}},\label{eq:rW}
\end{equation}
where $r_W^+$ lies on the exterior branch only for $U_1>0$ and $r_W^-$ always lies on the interior branch. For $U_1>0$, $W<0$ on $r_W^-<r<r_W^+$, $r\neq2M$, that is, on both sides of the horizon. For $U_1<0$, $W>w_0$ on the whole exterior branch, where the NEC is violated everywhere (Prop.~\ref{prop:nec}(a)), and $W<0$ on $0<r<r_W^-$, with $r_W^-<M$.

For the nonstationary Hessian sources $W<0$ wherever $U_1H<-w_0$, which happens somewhere whenever $U_1H$ is unbounded below on the domain. For $H_+$, which takes every real value on $\mathcal D_+$, this is the case for either sign of $U_1$, and $W$ vanishes and changes sign on the level set $H_+=-w_0/U_1$. For $F_1^+$ on $\mathcal M_K$, $W|_{\ku=0}=w_0+U_1\kv$ vanishes at $\kv=-w_0/U_1$, on the future horizon if $U_1<0$ and on the segment $\kv<0$ if $U_1>0$; $\Phi_1>0$ for all $\rho>0$ (Prop.~\ref{prop:modes}), so $F_1^+>0$ on $\mathcal D_+$ and, for $U_1>0$, $W>w_0$ there. For $H_+$ the level set is the hypersurface $v=v_W(r)\equiv r+2M\ln(r/2M)-w_0/U_1$ of the EF chart. It is spacelike, since $(\nabla H_+)^2=(1+2M/r)(1+4M^2/r^2)>0$ (Sec.~\ref{sec:dyn}), and it crosses the future horizon at $v=2M-w_0/U_1$; $W<0$ to its past if $U_1>0$ and to its future if $U_1<0$. For the Hessian source of $H_+$, positivity of $W$ can therefore be imposed only on subdomains where $U_1H_+>-w_0$, not on all of $\mathcal D_+$. Among the nonzero sources considered here, the canonical-scalar family is the only one for which $W$ can remain positive and all standard energy conditions hold throughout the full domain of the corresponding construction.\par

\subsection{\texorpdfstring{Invariants and the singularity $r=0$}{Invariants and the singularity r=0}}
For the $H_+$ source, in the EF and Kruskal closed forms (they agree),
\begin{equation}
T^\mu{}_\nu T^\nu{}_\mu=\frac{2c^2M^2\,(36M^2-4Mr-r^2)}{r^6},\label{eq:Tinv}
\end{equation}
which equals $3c^2/4M^2$ at $r=2M$ (finite on the future horizon), behaves as $72\,c^2M^4/r^6$ as $r\to0$ (the same $r^{-6}$ rate as the Kretschmann scalar $48M^2/r^6$) and as $-2c^2M^2/r^4$ at large $r$. At large $r$ the term $-2c^2M^2/r^4$ comes from the stationary radial flux of the Killing energy current $J^\mu=T^\mu{}_\nu\xi^\nu$, $\xi=\partial_t$, which is conserved, $\nabla_\mu J^\mu=0$: in Schwarzschild coordinates $J^r=T^r{}_t=-cM/r^2$ exactly, so $4\pi r^2J^r=-4\pi cM$ on every sphere of region I, an inward flux for $c>0$ and an outward one for $c<0$. The geometry is exactly Schwarzschild, yet it carries this stationary matter flux, compensated in Eq.~\eqref{eq:grav} by the auxiliary sector; the diagonal components are $O(r^{-3})$. The harmonic functions themselves diverge only logarithmically as $r\to0$ at finite points of the singular boundary $\ku\kv=1$, i.e.\ with $\ku$ and $\kv$ finite and nonzero: $H_+\sim-2M\ln\rho$ and, for every $k\geq1$, $F_k^+\sim B_k\kv^k\ln\rho$ and $F_k^-\sim B_k\ku^k\ln\rho$ with $B_k<0$ (Prop.~\ref{prop:modes}). The stealth fields built from them have $X,V=O(\ln\rho)$ and $Y,U=O(\ln^2\rho)$ when the respective coefficients are nonzero, e.g. $X\sim-2Mx\ln\rho$, $Y\sim2M^2x^2\ln^2\rho$, $U\sim-4M^2bx\ln^2\rho$ for $H_+$. For a Hessian source with a Frobenius-type expansion $H=L(t)\ln\rho+O(1)$ at fixed $t$, which can be differentiated term by term, the dominant, diagonal mixed components are $T^\mu{}_\nu\simeq(cML/r^3)\,\mathrm{diag}(1,3,-2,-2)$, while the off-diagonal ones are less singular (for $H_+$, $T^r{}_t=-cM/r^2$); invariantly, $T^\mu{}_\nu T^\nu{}_\mu\simeq18c^2M^2L^2/r^6$, which gives the $r\to0$ limit of Eq.~\eqref{eq:Tinv} for $H_+$, with $L=-2M$; for $F_k^+$, $L=B_ke^{kt/4M}$ in region II and $(-1)^kB_ke^{kt/4M}$ in region IV. The curvature singularity is therefore not regularized by any of these solutions.

\subsection{Scope of the sigma-model realization}
The covariant two-scalar realization of Prop.~\ref{prop:sigma} establishes an action and its variational equations, but it does not establish a physically natural matter sector. The fields $\Phi^A$ identify the orbit-space coordinates, and the couplings $\mathcal G_{AB}$ and $\mathcal V$ are reconstructed from the target tensor. Thus their functional form is selected by the desired background, rather than by an independent matter model. The kinetic and energy-condition restrictions established in Props.~\ref{prop:kinetic} and~\ref{prop:nec} apply to the specified Hessian sources; perturbative stability and absence of fine tuning have not been established. The separate canonical-scalar realization of Theorem~\ref{thm:canonical} is not subject to these matter-sector kinetic restrictions.

\subsection{Interpretation of the remaining consistency conditions}
\label{sec:remaining}
The preceding constructions resolve the local existence question but leave several distinct tests that cannot be inferred from regularity of the Schwarzschild metric alone.

\emph{Matter dynamics versus algebraic reconstruction.} A tensor obtained by moving the auxiliary terms of Eq.~\eqref{eq:grav} to the matter side is conserved when the auxiliary equations hold, but conservation alone does not identify a conventional matter Lagrangian. In Sec.~\ref{sec:matter} the stress tensor is derived from the scalar--Maxwell action and its Euler--Lagrange equations follow from the matter Noether identity because $\varphi'(r)\ne0$. In Secs.~\ref{sec:twofield} and \ref{sec:ksource} the two independent sigma-model fields serve as coordinates on the two-dimensional orbit space. Their gradients have full rank, so conservation of the reconstructed tensor, together with the Maxwell equations, implies both scalar equations. These are exact, but deliberately reconstructed, localized variational realizations; they do not establish uniqueness of the matter action.

\emph{Horizon regularity versus physical admissibility.} The divergent static reconstruction and smooth time-dependent Hessian tensors illustrate why regularity is a necessary but insufficient criterion. In particular, the NEC is a property of the physical tensor itself, independent of the matter action chosen to realize it: the obstruction of Prop.~\ref{prop:nec}(b) cannot be removed by an alternative realization of the same $H_+$ source. The kinetic-matrix obstruction of Prop.~\ref{prop:kinetic}, by contrast, pertains to the displayed sigma-model reconstruction. This distinction is essential when deciding whether a failure concerns the prescribed source or only the particular variational model.

\emph{Global extension and causal data.} A closed-form $H_+$ solution is smooth on $\kv>0$, including the future horizon, but is not regular at the past horizon or bifurcation sphere. Analytic boost-weight modes $F_k^\pm$ and smooth Cauchy solutions provide extensions through both horizons; the former are specified by the horizon recursion, equivalently by the confluent Heun function of Eq.~\eqref{eq:heunmodes}, not by an elementary closed expression. The convergence of an expansion for arbitrary prescribed horizon data is not established by the existence of individual modes; for analytic data it holds near the bifurcation sphere (Corollary~\ref{cor:class}). Finally, all nonconstant auxiliary configurations in this paper require homogeneous data not generated by the strictly retarded zero-data inverse operator on the Ricci-flat domain. An embedding into a collapse history would require solving the corresponding sourced, causal initial-value problem; it cannot be inferred by assigning nonzero data by hand.

These distinctions give a hierarchy of results: mathematical existence in the localized equations, exact realization by a covariant matter action, regularity on a specified spacetime domain, physical admissibility, and compatibility with the causal nonlocal prescription. For the Hessian-source families, the matter-sector positivity, energy-condition and effective-coupling ($W>0$, Sec.~\ref{sec:Wsign}) tests are not all satisfied. The canonical-scalar family of Thm.~\ref{thm:canonical} additionally has a positive physical scalar kinetic term and satisfies NEC, WEC, DEC, and SEC throughout its smooth domain. Perturbative stability of the complete localized auxiliary sector has not been established, and none of these nontrivial homogeneous configurations satisfies the strict causal zero-data prescription.

\subsection{Comparison of the solutions}
\label{sec:comparison}
The results can be compared along three independent axes: whether the physical stress tensor vanishes, the region on which the auxiliary fields and reconstructed couplings are regular, and whether the configuration satisfies the causal initial-data prescription. Table~\ref{tab:compare} collects these distinctions. In particular, a nontrivial auxiliary configuration is not by itself evidence of nonvanishing matter: the stealth families have $T_{\mu\nu}=0$ exactly, whereas the Hessian families have $T_{\mu\nu}\ne0$ whenever the corresponding Hessian is nonzero. The classes also differ in the distortion functions for which they exist. The Hessian sources require only finite $f(0)$ and $f_Y(0)$ and therefore solve the localized model of Ref.~\cite{DeserWoodard2019}, though not its causal version with the retarded zero-data prescription (Prop.~\ref{prop:retarded}). The stealth families derived from Lemma~\ref{lem:stealth}, with $X=xH$ and $x\neq0$, require $f$ affine, with slope $2b/x$, on the range of $Y$; for the function of Ref.~\cite{DeserWoodard2019} they reduce to the screened configurations of Corollary~\ref{cor:screened}(a), on domains where $H$ is bounded. These families do not exhaust the stealth solutions: $X=0$, $Y=Y_0$, $U=U_0$, $V=bH$ is stealth for any $f$ differentiable at $Y_0$ (Sec.~\ref{sec:model}), and nonaffine static branches exist (Sec.~\ref{sec:static}). The canonical source exists for $f\equiv0$, for any affine $f$ and, on domains where $Y<0$, for the function of Ref.~\cite{DeserWoodard2019} (Corollary~\ref{cor:screened}(b)).

The regularity entries in Table~\ref{tab:compare} are properties of the auxiliary fields and, where present, their reconstructed matter couplings on the indicated domains. In particular, the logarithmic static branch and the $H_+$ branch differ not merely by a coordinate transformation but by their harmonic data. The divergence of the static radial flux cannot be removed by expressing it in a horizon-regular chart, whereas the $H_+$ solution is genuinely smooth across the future horizon. Its limited domain is recorded separately from its local regularity.

The canonical-scalar row is distinguished by positive material energy and exact compensation by the auxiliary sector. The comparison of the explicit $k=1$ Heun mode and localized Cauchy data also illustrates that regularity at both horizons need not imply spatial localization. The relevant restriction is therefore a property of the chosen harmonic input, rather than of the coordinate system or distortion function.\par
The analytic boost-weight modes address global extension; their individual regularity does not establish convergence of arbitrary superpositions, as discussed in Corollary~\ref{cor:class}. Independently, the kinetic and NEC entries in Table~\ref{tab:compare} distinguish the particular matter reconstruction from invariant properties of its stress tensor. For the Hessian sources, these restrictions are quantified in Propositions~\ref{prop:kinetic} and~\ref{prop:nec}, rather than inferred solely from horizon regularity.

The ``retarded'' entries in Table~\ref{tab:compare} refer throughout to the precise hypotheses of Proposition~\ref{prop:retarded}. Consequently, the existence of nonconstant homogeneous solutions in the localized equations is a separate statement from the existence of a compatible causal history. Section~\ref{sec:disc} summarizes the physical significance of these distinctions.
\begin{table}[t]
\caption{Comparison of the solution classes (``reg.'' = analytic/finite in components; ``sing.'' = divergent). Retarded: admissible under the strict zero-data prescription. The Hessian sources (rows 2, 4, 6) need only finite $f(0)$ and $f_Y(0)$ and solve the localized model of Ref.~\cite{DeserWoodard2019}; the stealth rows use families of Lemma~\ref{lem:stealth}, which need $f$ affine on the range of $Y$ (other stealth configurations, Sec.~\ref{sec:comparison}).}
\label{tab:compare}
\scriptsize
\setlength{\tabcolsep}{2pt}
\renewcommand{\arraystretch}{1.12}
\begin{tabular}{@{}lll@{}}
\toprule
\parbox[t]{1.20cm}{\raggedright Solution\strut} & \parbox[t]{1.48cm}{\raggedright Horizons (future / bifurcation / past)\strut} & \parbox[t]{3.65cm}{\raggedright Source, behavior and matter\strut}\\
\midrule
\parbox[t]{1.20cm}{\raggedright Static $\chi$ stealth (Prop.~\ref{prop:staticaux})\strut} & \parbox[t]{1.48cm}{\raggedright sing. / sing. / sing.\strut} & \parbox[t]{3.65cm}{\raggedright $T_{\mu\nu}=0$; log divergence at $2M$; no matter action; retarded: no.\strut}\\
\addlinespace[2pt]
\parbox[t]{1.20cm}{\raggedright Static scalar--magnetic (Sec.~\ref{sec:matter})\strut} & \parbox[t]{1.48cm}{\raggedright sing. (poles) / sing. / sing.\strut} & \parbox[t]{3.65cm}{\raggedright $T_{\mu\nu}\ne0$; $U\sim\ln r$, $T^\mu{}_\nu\sim r^{-3}$ at $r\to0$; $T^\mu{}_\nu=O(r^{-3})$ at $\infty$; variational $\epsilon(\varphi)$, $h(\varphi)$, $\mathcal V(\varphi)$; $\operatorname{sgn}\epsilon=\operatorname{sgn}[U_1(r-M)]$; NEC violated (Prop.~\ref{prop:nec}a); $W$ changes sign (in the exterior only if $U_1>0$; Sec.~\ref{sec:Wsign}); retarded: no.\strut}\\
\addlinespace[2pt]
\parbox[t]{1.20cm}{\raggedright Stealth $H_+$ (closed form)\strut} & \parbox[t]{1.48cm}{\raggedright reg. / sing. ($\ln\kv$) / sing.\strut} & \parbox[t]{3.65cm}{\raggedright $T_{\mu\nu}=0$; $X\sim\ln r$, $Y\sim\ln^2r$ at $r=0$ (likewise $V$, $U$ if $b\neq0$); grows as $t$ ($X$, and $V$ if $b\neq0$) and $t^2$ ($Y$, and $U$ if $b\neq0$); no matter action; retarded: no.\strut}\\
\addlinespace[2pt]
\parbox[t]{1.20cm}{\raggedright Hessian source $H_+$\strut} & \parbox[t]{1.48cm}{\raggedright reg. / sing. / sing. (components; invariants finite)\strut} & \parbox[t]{3.65cm}{\raggedright $T_{\mu\nu}\ne0$; diagonal $T^\mu{}_\nu\sim r^{-3}$ at $r\to0$ and $O(r^{-3})$ at $\infty$; radial flux $T^r{}_t=-cM/r^2$; two scalars + monopole; indefinite $\mathcal G_{AB}$ at the future horizon; NEC violated at $\ku=0$ for either sign of $c$; $W$ changes sign on $v=v_W(r)$; retarded: no.\strut}\\
\addlinespace[2pt]
\parbox[t]{1.20cm}{\raggedright Stealth $F_k^\pm$\strut} & \parbox[t]{1.48cm}{\raggedright reg. / reg. / reg.\strut} & \parbox[t]{3.65cm}{\raggedright $T_{\mu\nu}=0$; $F_k^\pm\sim\ln r$ at $r=0$ (all $k\ge1$, Prop.~\ref{prop:modes}), so $X\sim\ln r$, $Y\sim\ln^2r$ (likewise $V$, $U$ if $b\neq0$); no decay at $\infty$; no matter action; retarded: no.\strut}\\
\addlinespace[2pt]
\parbox[t]{1.20cm}{\raggedright Hessian source $F_1^+$\strut} & \parbox[t]{1.48cm}{\raggedright reg. / reg. / reg.\strut} & \parbox[t]{3.65cm}{\raggedright nontrivial $T_{\mu\nu}$, vanishing at the bifurcation sphere; diagonal $T^\mu{}_\nu\sim r^{-3}$ at $r\to0$, exponential growth at $\infty$; two scalars + monopole; $\det\mathcal G\le0$ on $\ku=0$ (degenerate at $\kv=-Q/4cM^2$ if $c<0<Q$); NEC violated on $\ku=0$, $\kv>0$, iff $c>0$, just inside if $c<0$ (Prop.~\ref{prop:nec}d,e); $W$ changes sign on $\mathcal M_K$; retarded: no.\strut}\\
\addlinespace[2pt]
\parbox[t]{1.20cm}{\raggedright Canonical scalar (Thm.\ \ref{thm:canonical})\strut} & \parbox[t]{1.48cm}{\raggedright reg. / reg. / reg. for smooth $H$ on $\mathcal M_K$\strut} & \parbox[t]{3.65cm}{\raggedright $T_{\mu\nu}\ne0$ where $\nabla H\ne0$; $W$ constant, positive for $U_0>-1-f(Y_0)$; same $T_{\mu\nu}$ for any affine $f$, incl.\ $f\equiv0$ (Cor.~\ref{cor:screened}b); one canonical massless scalar; NEC/WEC/DEC/SEC hold; $r=0$ not cured; auxiliary stability open; retarded: no.\strut}\\
\bottomrule
\end{tabular}
\end{table}
\section{Discussion and conclusions}
\label{sec:disc}
We have analyzed the possibility of nonvanishing material content on the \emph{exact} Schwarzschild background in the localized revised Deser--Woodard theory. The principal lesson is that three notions must not be conflated: nonconstant auxiliary fields, a nonzero physical stress tensor derived from a covariant matter action whose field equations are satisfied, and a solution compatible with the original causal nonlocal prescription.

First, on any Ricci-flat background a harmonic function generates an exact stealth family with $K_{\mu\nu}=0$, constant $W=1+U+f(Y)$, and $T_{\mu\nu}=0$; the family of Lemma~\ref{lem:stealth} requires $f$ affine on the range of $Y$, whereas $X=0$, $Y=Y_0$, $U=U_0$, $V=bH$ is stealth for any $f$ differentiable at $Y_0$. A second construction, with $X=Y=V=0$ and $U=U_0+U_1H$, gives the conserved and traceless Hessian source $\kappa^2T_{\mu\nu}=-U_1\nabla_\mu\nabla_\nu H$, which is nonzero wherever $U_1\nabla_\mu\nabla_\nu H\neq0$; it requires only finite $f(0)$ and $f_Y(0)$ and therefore holds for the distortion function of Ref.~\cite{DeserWoodard2019}. A third, with $X=0$ and $Y$, $V$ (and, for affine $f$, $U$) linear in $H$ (Corollary~\ref{cor:screened}(b)), reproduces the stress tensor of a canonical massless scalar globally for $f\equiv0$ and for any globally affine $f$, provided that $H$ is globally smooth, and locally in the screened sector of Ref.~\cite{DeserWoodard2019}, on domains where $Y<0$. Thus Ricci flatness alone does not forbid a nonzero source in the \emph{localized} equations, although the stealth family does not represent ordinary matter.

Second, the static sector is strongly constrained by horizon regularity. In vacuum the radial metric equations require $W'=0$. More generally, when all four stationary, spherically symmetric auxiliary fields satisfy the auxiliary equations and are continuously differentiable across the future horizon, their homogeneous radial fluxes vanish and the fields become constant; for a continuous material stress tensor, the complete localized metric equation then requires the \emph{total} material tensor to vanish throughout the connected domain, for any $f$ differentiable at the attained values of $Y$, including that of Ref.~\cite{DeserWoodard2019} (Theorem~\ref{thm:DW}); individual matter fields with mutually canceling contributions are not excluded. The static analysis also shows that $\rho_{\rm m}+p_t$ vanishes at the photon sphere $r=3M$ whenever $W'$ is finite (Prop.~\ref{prop:master}), so that the tangential null energy condition is saturated there, and it gives a more general obstruction to nonconstant radial profiles of $X$ and $Y$ between two simple horizons bounding a region with $A<0$, provided that $Y'$ remains bounded at both horizons (Theorem~\ref{thm:two}). The explicit scalar--magnetic reconstruction with a monotone arctangent scalar does satisfy the complete variational equations separately for $r>2M$ and $0<r<2M$. Its logarithmic auxiliary mode and scalar-dependent kinetic and gauge couplings, however, diverge at $r=2M$, and for $U_1\neq0$ the scalar and electromagnetic kinetic couplings vanish at $r=M$ and $r=3M$, respectively, where the corresponding field equations degenerate. It is not a regular horizon-crossing material solution, and, for $w_0=1+U_0+f(0)>0$, its admissibility fails on each branch: for $U_1>0$ the coefficient $W$ of the Einstein tensor becomes negative on both sides of the horizon and the NEC fails for $r>3M$, while for $U_1<0$ the NEC fails throughout the exterior and $W<0$ near $r=0$ (Sec.~\ref{sec:admiss}).

Third, time dependence changes the conclusion. Harmonic EF fields and their Lambert-function Kruskal representations provide closed-form stealth and nonzero-source configurations smooth across the future horizon. The Hessian source of $H_+$ cannot be realized by the single-scalar--magnetic model of Sec.~\ref{sec:matter} with regular fields and couplings at the future horizon, since its two radial null contractions have opposite signs (Sec.~\ref{sec:dyn}); this motivates the two-scalar reconstruction. A two-scalar sigma model with magnetic flux realizes the nonzero tensor through an explicit covariant action, with its scalar equations following from the Noether identity. The $H_+$ source carries a stationary radial energy flux, $4\pi r^2T^r{}_t=-4\pi cM$ through every sphere of the exterior, balanced in the metric equation by the auxiliary sector, so that the geometry remains exactly Schwarzschild. Analytic Kruskal boost-weight modes extend through both horizons and the bifurcation sphere. The nontrivial modes of integer boost weights $\pm k$, with $k\geq1$, admit a confluent-Heun representation (Eq.~\eqref{eq:heunmodes}); their Frobenius series centered at $\rho=1$ have radius of convergence exactly one, and their radial profiles are positive for all $r>0$, diverge logarithmically at $r=0$, and satisfy $\rho\Phi_k\to C_k\in(1,\infty)$ as $\rho\to\infty$, so that the modes grow exponentially in $r$ at fixed Schwarzschild time (Prop.~\ref{prop:modes}). This growth does not prevent localized solutions, which follow from compactly supported Cauchy data (Theorem~\ref{thm:cauchy}). The associated recursion and the global Cauchy theorem establish different forms of existence and do not prove convergence of an arbitrary prescribed horizon-mode expansion; for analytic horizon data the expansion converges near the bifurcation sphere (Corollary~\ref{cor:class}).

The physical restrictions depend on the source. The canonical-scalar family of Theorem~\ref{thm:canonical} has nonzero physical matter with positive kinetic energy, is smooth on the full Kruskal extension wherever $r>0$ and $H$ is smooth, and obeys NEC, WEC, DEC, and SEC everywhere. The same stress tensor arises from Corollary~\ref{cor:screened}(b), globally for $f\equiv0$ or a globally affine $f$ and locally in the screened sector of Ref.~\cite{DeserWoodard2019}, with constant $W$ that is positive for a suitable $U_0$; it is therefore a property of the homogeneous modes of the localized auxiliary system rather than of the distortion function. The Ricci-flat geometry is maintained by the exact cancellation between the physical scalar stress tensor and the effective auxiliary contribution, $T^{\rm(aux,eff)}_{\mu\nu}=-T_{\mu\nu}$ (Sec.~\ref{sec:kcanonical}): although the physical matter satisfies all standard energy conditions, the effective auxiliary stress violates the NEC wherever $k^\mu\nabla_\mu\varphi\neq0$. This cancellation does not by itself establish the existence of a propagating ghost. In contrast, the Hessian source built on $H_+$ violates the null energy condition at the future horizon for either sign of its amplitude, independently of which matter model reproduces that tensor. For the two-horizon mode $F_1^+$ the null energy condition fails on the future horizon for $c>0$ and, for $c<0$, holds at its points but fails immediately inside the black hole, so that for no $c\neq0$ does it hold on a neighborhood of a future-horizon point (Prop.~\ref{prop:nec}); we do not claim NEC violation for arbitrary regular sources. The reconstructed two-scalar kinetic matrix is not positive definite there (indefinite for $H_+$; indefinite or degenerate, with $\det\mathcal G\le0$, for $F_1^+$), and neither perturbative stability nor a ghost-free realization has been demonstrated. In addition, the coefficient $W=w_0+U_1H$ of the Einstein tensor cannot remain positive throughout the full domains of the explicitly analyzed nontrivial Hessian configurations based on $\chi$, $H_+$ and $F_1^+$, under the assumptions of Sec.~\ref{sec:Wsign}, whereas it can be chosen constant and positive in the stealth and canonical families. The solutions do not remove the curvature singularity at $r=0$, and the closed-form $H_+$ branch does not extend smoothly across the past horizon. These limitations are not coordinate artifacts and should not be obscured by the regularity of the Schwarzschild metric at the horizons.

Taken together, these results establish a qualified existence statement: exact Schwarzschild geometry can support canonical matter in the localized variational theory, but this construction requires independent homogeneous auxiliary data. The distinction between the globally affine models (including $f\equiv0$) and the screened domains $Y<0$ of the revised distortion is essential to specifying the domain of validity. Proposition~\ref{prop:retarded} identifies a separate obstruction: on a globally hyperbolic Ricci-flat domain with strictly retarded vanishing auxiliary Cauchy data, the four fields vanish and so does the material tensor. The $f\equiv0$ case exposes the enlargement of the solution space introduced by localization, not an exception to the vacuum character of Schwarzschild in ordinary general relativity. A natural next step is to investigate whether a causal collapse solution can generate such auxiliary data through the full sourced evolution, rather than prescribing them independently on a Ricci-flat region. Equally important is the perturbative stability of the canonical branch in the unrestricted localized theory, where the sign of the physical scalar kinetic term alone does not control the coupled gravitational and auxiliary dynamics.


\begin{acknowledgments}
MER thanks Conselho Nacional de Desenvolvimento Científico e Tecnológico - CNPq, Brazil, for partial financial support.
FSNL acknowledges financial support from Fundação para a Ciência e a Tecnologia (FCT), under the Scientific Employment Stimulus contract CEECINST/00032/2018 and research grant UID/04434/2025.
\end{acknowledgments}

\section*{Tool Use}
ChatGPT (OpenAI) was used to assist with manuscript formatting, language editing, and the cross-checking of mathematical calculations. All AI-assisted outputs were critically reviewed and verified by the authors, who retain full responsibility for the scientific results, interpretations, and final content of the manuscript.


\end{document}